\documentclass[12pt]{article}

\usepackage{bm}
\usepackage{float}
\usepackage{relsize}
\usepackage{array}
\usepackage{fullpage}
\usepackage{amsfonts}
\usepackage{amsmath}
\usepackage{setspace}
\usepackage{easybmat}
\usepackage{slashed}
\usepackage{amsmath}
\usepackage{amssymb}
\usepackage{graphicx}
\usepackage{verbatim}
\usepackage{caption}
\usepackage{subcaption}
\usepackage{makecell}
\usepackage{hyperref}

\usepackage{hyperref}

\usepackage{environ}
\usepackage{tikz}

\usetikzlibrary{decorations.markings}
\usetikzlibrary{arrows.meta}
\usetikzlibrary{decorations.pathreplacing}

\allowdisplaybreaks
\def\timesbox{\hbox{$\scriptscriptstyle\times$}}
\def\ant{ {{\lower 1ex  \timesbox} \atop {\raise 1.5ex  \timesbox}}}
\def\f{\frac}
\def\pa{\partial}
\def\non{\nonumber\\}
\def\a{\alpha}
\def\b{\beta}

\def\d{\delta}
\def\e{\epsilon}
\def\g{\gamma}

\def\l{\lambda}
\def\m{\mu}
\def\n{\nu}
\def\o{\omega}

\def\s{\sigma}
\def\t{\tau}
\def\th{\theta}
\def\D{\Delta}

\def\G{\Gamma}

\def\lp{\lambda^{\prime}}

\newcommand{\mathsym}[1]{{}}
\newcommand{\unicode}[1]{{}}

\newcommand{\be}{\begin{equation}}
\newcommand{\ee}{\end{equation}}
\newcommand{\beqa}{\begin{eqnarray}}
\newcommand{\eeqa}{\end{eqnarray}}
\newcommand{\bsp}{\begin{split}}
\newcommand{\esp}{\end{split}}
\newcommand{\bgth}{\begin{gather}}
\newcommand{\egth}{\end{gather}}

\newcommand{\tr}{\hbox{tr}}

\title{The Alternate Fate of Fermions in AdS: Spectral Contours and Boundary Conditions }
\author{Biki Bishwakarma$^{a}$\footnote{bikibishwakarma8759@gmail.com}, Astha Kakkar$^{b}$\footnote{asthakakkar8@gmail.com}   and 
Swarnendu Sarkar$^{a}$\footnote{swarnen@gmail.com}\\
$^a$\small{{\em Department of Physics, Vidyasagar University,}}\\
\small{{\em Midnapore 721102, India}}\\
$^b$\small{{\em Indian Institute of Technology Kanpur,
}}\\ 
\small{{\em Kalyanpur, Kanpur 208016, India}}\\
}

\date{}

\begin{document}

\maketitle
\abstract{We present an analysis of fermions with the alternate quantization in Euclidean and thermal AdS$_{d+1}$ by studying their one-loop partition functions. Following the proposal for the scalars in \cite{Bishwakarma:2026xhq}, the partition function computation for the fermions involves an analytic continuation from $\D_+$ corresponding to the standard quantization to $\D_-$ corresponding to the alternate quantization. We show that this continuation can be achieved by altering the contour prescription for the integral over eigenvalue ($\lambda$) of the Dirac operator as compared to the integral in \cite{Kakkar:2023gzu} for the standard quantization. We further verify this prescription by evaluating the partition functions from the two-point functions corresponding to the two quantization schemes. Using these results we study the phase structure of Gross-Neveu models in AdS and highlight the differences between the two quantizations.}

\newpage

\tableofcontents

\section{Introduction}

An important feature of the study of quantum field theories in AdS is the role played by boundary conditions. Since AdS spacetime is endowed with a conformal boundary, the choice of boundary conditions is an essential part of defining a theory. It has long been known that for fields whose masses lie within an appropriate range, more than one consistent boundary condition may be valid and allowed, leading to different quantizations of the same bulk theory \cite{Klebanov:1999tb}. In the context of the AdS/CFT correspondence \cite{Aharony:1999ti}, these different choices are associated with distinct conformal dimensions of the corresponding boundary operators and, consequently, different boundary theories. While the standard quantization has been extensively investigated, the alternate quantization too provides an equally interesting possibility and has important implications for the structure and dynamics of quantum field theories in AdS. These boundary conditions can be related through renormalization group flows generated by suitable  boundary deformations \cite{Witten:2001ua}-\cite{Hartman:2006dy}. Recent investigations of theories in AdS have demonstrated that this freedom in choosing boundary conditions can have nontrivial consequences for boundary correlation functions, free energies, and the structure of interacting theories \cite{Krishnan:2016mcj}-\cite{Bishwakarma:2026xhq}. Other studies in AdS include computation of effective potentials and phase space analysis \cite{Burgess:1984ti}-\cite{Das:2006wg}, infrared regularization due to AdS length scale \cite{Callan:1989em}-\cite{Ankur:2026ylr}, loop computations, analytic structures, non-perturbative analysis \cite{Carmi:2019ocp}-\cite{Antunes:2025iaw} and AdS RG flows \cite{Meineri:2023mps}-\cite{Antunes:2021abs}.  

For fermionic fields, the possibility of alternate quantization arises within a restricted range of the fermion mass. In particular, for a Dirac fermion propagating in AdS$_{d+1}$, both the standard and alternate quantizations are admissible when the mass (in units of AdS radius) satisfies $|m_f| \le 1/2$, which is seen as follows. The asymptotic solutions of a massive Dirac equation near the conformal boundary $(y \to 0$ in Poincar\'e  coordinates (\ref{poincare})) contain two independent components:

\begin{equation}
\psi_{+}(\vec{x}, y) \sim y^{1 + \Delta_{-}} \left[ \varphi_{0+}(\vec{x}) + \mathcal{O}(y^{2}) \right] + y^{\Delta_{+}} \left[ \chi_{0+}(\vec{x}) + \mathcal{O}(y^{2}) \right]
\end{equation}
and
\begin{equation}
\psi_{-}(\vec{x}, y) \sim y^{\Delta_{-}} \left[ \chi_{0-}(\vec{x}) + \mathcal{O}(y^{2}) \right] + y^{1 + \Delta_{+}} \left[ \varphi_{0-}(\vec{x}) + \mathcal{O}(y^{2}) \right]
\end{equation}
where $\psi=\psi_{+}+\psi_{-}$ with $\Gamma_y\psi_{\pm}=\pm\psi_{\pm}$ and $\Delta_{\pm} = \frac{d}{2} \pm |m_f|$. The absolute value of $m_f$ in $\Delta_{\pm}$ arises from the fact that with $m_f \to -m_f$ simply interchanges the chiralities $\psi_{\pm}$. These expansions show two independent asymptotic branches. One contains terms proportional to $y^{\Delta_+}$ in $\psi_+$ and $y^{1+\Delta_+}$ in $\psi_-$; the other contains terms proportional to $y^{\Delta_-}$ in $\psi_-$ and $y^{1+\Delta_-}$ in $\psi_+$. The relative powers of the two projected components within each branch are dictated by the first-order Dirac equation. Thus, the two branches represent the two independent asymptotic boundary data of the full bulk fermion.

In standard quantization, the coefficient of the slower-falling branch, proportional to $y^{\Delta_-}$ in $\psi_-$, is identified with the boundary source, while the coefficient of the $y^{\Delta_+}$ branch in $\psi_+$ determines the expectation value of the dual fermionic operator. Alternate quantization interchanges the roles of these two branches. The two quantizations therefore correspond to different boundary conditions for the full bulk fermion, rather than to independent theories of its individual radial projections
\cite{Henningson:1998cd}-\cite{Henneaux:1998ch}. From the point of view of the boundary theory, unitarity of a spin 1/2 CFT gives $\Delta \geq \frac{d - 1}{2}$. $\Delta_{+}$ obviously satisfies this bound. However, this also allows operators of dimensions $\Delta_{-}$ as long as $|m_f| \leq 1/2$. Thus for $-1/2 \leq m_f \leq 1/2$, two possible theories exist on the boundary.

The finite-temperature behaviour of quantum field theories in AdS provides another interesting direction of investigation. In the Euclidean formulation, finite temperature is introduced by compactifying the Euclidean time direction in the global coordinates with period $\b=1/T$. One-loop partition functions provide a systematic framework for studying the thermal contributions of quantum fields in AdS to leading order. Recent studies have developed methods for evaluating these partition functions using the eigenfunctions of the relevant differential operators and have applied them to investigate the finite-temperature phase structure of theories \cite{Bishwakarma:2026xhq}, \cite{Kakkar:2022hub}-\cite{Kakkar:2026nqp}. These spectral methods provide an alternative to the existing approaches in the literature for computing one-loop partition functions in both Euclidean and thermal AdS \cite{Camporesi:1990wm}-\cite{Kraus:2020nga}.

Despite the progress in understanding fermionic theories in AdS and their thermal properties, the interplay between finite temperature and alternate fermionic quantization deserves further investigation. In particular, it is natural to ask how the choice of quantization influences the computation of partition function and furthermore to the finite-temperature properties of the theory.  At this point it is important to emphasize that, in the spectral approach to the partition function, the choice of boundary quantization is not manifest in the eigenfunction basis. This motivates us to investigate whether the change from standard to alternate quantization can be implemented through an appropriate prescription for the integration contour of the spectral parameter. This analysis is done in the initial parts of the paper. A separate procedure that tunes in the boundary conditions, involves computing the same partition functions from the Green's function.  We show that the results using the two-point function match with those computed using contour prescriptions. The agreement between the two approaches provides an independent verification that the modified contour prescription reproduces the partition function corresponding to alternate quantization, with the analytic continuation \(\Delta_+\rightarrow\Delta_-\). The contour prescription thus provides a spectral method for computing the alternate-quantization partition function, analogous to the scalar case \cite{Bishwakarma:2026xhq}. Having established this, some essential properties of the partition functions such as sensitivity to the unitarity bound and convergence of the finite temperature series are then analyzed.

We next turn to some applications and examine how the change in boundary conditions affects the thermal contribution to the effective action and the resulting physical properties of the Gross-Neveu model in AdS$_2$ and AdS$_3$. We identify regions in parameter space, both analytically and numerically, exhibiting different qualitative behaviours of the effective potential at zero and finite temperatures. Unlike in the standard quantization, the unitarity bounds impose additional constraints on the allowed parameter space in the alternate quantization. As observed for certain scalar field theories in \cite{Bishwakarma:2026xhq}, we find that the effective potential is unbounded from below, although metastable minima exist in some regions of parameter space.

The rest of the paper is organized as follows. In section \ref{sectionpf} we compute partition functions for fermions obeying the alternate boundary condition. This begins with two possible contour prescriptions for Euclidean AdS in sections \ref{fpresc1} and \ref{fpresc2} respectively and thereafter we compute the the thermal AdS partition function in section \ref{presth}. We further support our analytically continued result obtained through the proposed contour prescriptions by computing the partition functions from the two-point functions corresponding to both the standard and the alternate boundary conditions in section \ref{tr2pt}. In section \ref{proptr} we study some properties of these partition functions, concentrating on the zero temperature case in section \ref{proptr0} and the finite temperature results in section \ref{proptrth}. We then in section \ref{gnphases} apply these leading order results to study the phases of the Gross-Neveu model with the alternate quantization focusing on AdS$_3$ in section \ref{gnphases3} and AdS$_2$ in section \ref{gnphases2}. Finally we conclude with a layout of possible future studies in section \ref{disc}. We also review the fermion two-point functions for both standard and alternate quantizations  in appendix \ref{appG}.

\subsection{Basic setup}

In this section we review the basic setup of the spectral construction for fermions. We begin with the following Dirac action in Euclidean AdS$_{d+1}$

\begin{equation}
S=-\int d^{d+1}x \sqrt{g}\left[\bar{\psi}(\slashed{D}+M_f(\phi_{cl})\psi\right].
\end{equation}

In general $M_f(\phi_{cl})$ would be a function of scalar expectation value $\phi_{cl}$ and bare fermion mass $m_f$. The Dirac operator $\slashed{D}$ is given by

\beqa\label{cder}
\slashed{D}\psi=\g^MD_M\psi=\e^M_a\G^a\left(\pa_M+\f{1}{8}\o_M^{bc}[\G_b,\G_c]\right)\psi
\eeqa
where $\e^M_a$ is the vielbein and $\o_M^{bc}$ the spin connection. The Euclidean Gamma matrices satisfy $\{\G_b,\G_c\}=2\d_{bc}$. 
The one-loop partition function obtained by integrating over the fermion field is,

\begin{eqnarray}
Z=\det[\slashed{D}+M_f(\phi_{cl})]
=\exp\left(\mbox{tr}\log[\slashed{D}+M_f(\phi_{cl})]\right)
\end{eqnarray}
which gives

\beqa
\log Z=\mbox{tr}\log[\slashed{D}+M_f(\phi_{cl})].
\eeqa
The $\log$ of the trace can be obtained, up to a constant (independent of $\phi_{cl}$),  by integrating 

\beqa\label{trf}
\mbox{tr}\left[ \frac{1}{\slashed{D}+M_f(\phi_{cl})}\right].
\eeqa

In \cite{Kakkar:2023gzu} this trace is computed using the spectral representation which involve finding the eigenfunctions of the Dirac operator $\slashed{D}$. The resulting partition function agrees with the
known result for standard quantization.  Our aim here is to extend the same procedure that reproduces the result for alternate quantization. This is similar to the procedure followed in \cite{Bishwakarma:2026xhq} for scalars which involves modifying the contour for integration over the spectral parameter $\lambda$ (defined in (\ref{diraceq}). At this point we would like to emphasize that the identification with alternate quantization follows from the resulting spectrum and partition function. The boundary condition on the massive spinor is not imposed independently in our spectral analysis. That these results indeed correspond to those for alternate quantization is justified through a seperate analysis of two-point functions in section \ref{tr2pt}. Till then we shall continue to use the nomenclature standard/alternate quantization.

In the following we continue with some further details from \cite{Kakkar:2023gzu} that would be the basis for the present analysis. We first seek the solution to the following eigenvalue equation

\beqa\label{diraceq}
\slashed{D}\psi= i\l\psi.
\eeqa
We shall be using metric of AdS$_{d+1}$ in Poincar\'e coordinates 

\beqa\label{poincare}
ds^2=\f{L^2}{y^2}\left(dy^2+\eta_{\mu\nu}dx^{\mu}dx^{\nu}\right).
\eeqa
In these coordinates, $\e^M_a=y\d^M_a$ and $\o^{bc}_M=(\d^a_y\d^b_M-\d^a_M\d^b_y)/y$. Thus $\slashed{D}=y\G^a\pa_a-\frac{d}{2}\G_y$. Writing the Dirac fermion $\psi$ as 
\beqa
\psi=\left(\begin{array}{c}a_+\psi_{+}\\ a_-\psi_{-}\end{array}\right)
\eeqa
where $\G_y\psi_{\pm}=\pm\psi_{\pm}$. When $d+1$ is even $\psi_{\pm}$ have $2^{\frac{d-1}{2}}$ components and $a_{\pm}$ are $2^{\frac{d-1}{2}}\times2^{\frac{d-1}{2}}$ constant matrices. We have the following first order differential equations from (\ref{diraceq}) 

\beqa\label{diraccoup}
a_+y\pa_y\psi_+-a_+\frac{d}{2}\psi_+ + a_- y\G_i\pa_i\psi_-&=&i\l \psi_+a_+\non
-a_-y\pa_y\psi_-+a_-\frac{d}{2}\psi_- + a_+ y\G_i\pa_i\psi_+&=&i\l \psi_-a_-
\eeqa

The gamma matrices appearing in the above equation are representations of the $d$-dimensional Clifford algebra, although we keep the same symbol as those satisfying the $d+1$-dimensional algebra.  
The equations (\ref{diraccoup}) can be decoupled into a set of second order differential equations which, on re-scaling $\psi_{\pm}=y^{\f{d+1}{2}} \tilde{\psi}_{\pm}$ and writing $\tilde{\psi}_{\pm}(\vec{x},y)=e^{i\vec{k}.\vec{x}}\tilde{\psi}_{\pm}(y)$, have the following form
\beqa\label{difff}
y^2\pa_y^2\tilde{\psi}_{\pm}+y\pa_y\tilde{\psi}_{\pm}-\left[k^2y^2+(i\l\mp\frac{1}{2})^2\right]\tilde{\psi}_{\pm}=0.
\eeqa  
The solutions to (\ref{difff}) are given by modified Bessel functions of the second kind  $\psi_{\pm}(ky)=(ky)^{\frac{d+1}{2}}K_{i\l\mp \frac{1}{2}}(ky)$. The solution must also satisfy the Dirac equation (\ref{diraceq}), this implies that

\beqa
i \G_i k_i a_+ = k a_-.
\eeqa
The above relation gives the following eigenfunction

\beqa\label{eigenf}
\psi_{\vec{k},\l}(\vec{x},y)=\left(\begin{array}{c}\psi_{+}(ky)\\ \frac{i\G_ik_i}{k}\psi_{-}(ky)\end{array}\right)e^{i\vec{k}.\vec{x}}. 
\eeqa

For each pair of $\psi_{\pm}$, the eigenfunctions are normalized as 

\beqa\label{normf}
&&\int d^{d+1}x\sqrt{g}~\psi^{\dagger}_{\vec{k}^{\prime},\lp}(\vec{x},y)\psi_{\vec{k},\l}(\vec{x},y)\non
&=&\int d^{d+1}x ~e^{i(\vec{k}-\vec{k}^{\prime}).\vec{x}}(k^{\prime}k)^{\f{d+1}{2}}\left[K_{i\l-\frac{1}{2}}(ky)K_{-i\lp-\frac{1}{2}}(k^{\prime}y)+ K_{i\l+\frac{1}{2}}(ky)K_{-i\lp+\frac{1}{2}}(k^{\prime}y)\right]\non
&=&(2\pi)^d\d^{d}(\vec{k}-\vec{k}^{\prime})k^d\d(\l-\lp)/\m(\l)
\eeqa
where
\beqa\label{measuremu1}
\m(\l)=\f{1}{\pi \G\left(\frac{1}{2}+i\l\right)\G\left(\frac{1}{2}-i\l\right)}=\f{1}{\pi^2}\cosh(\pi\l).
\eeqa

\section{Partition functions in alternate quantization}\label{sectionpf}

In this section we use the spectral form of the trace and show that with changes of contour prescription for the integral over the spectral parameter $\lambda$ one obtains results consistent with those of alternate quantization. We also fix $L=1$ throughout this section for simplicity.

\subsection{Euclidean AdS: Prescription 1}\label{fpresc1}

We begin with the spectral representation of the trace for fermions with standard quantization which was derived in \cite{Kakkar:2023gzu}

\beqa
\tr\left[\frac{1}{\slashed{D}+M_f}\right]_S&=&\int d^{d+1}x\sqrt{g}\int \f{d^dk}{(2\pi)^d}\f{1}{k^d}\int_{-\infty}^{\infty}\f{d\l ~\m(\l)}{i\l+M_f}\psi^{\dagger}_{\vec{k},\l}(\vec{x},y)\psi_{\vec{k},\l}(\vec{x},y)\label{trzerotf1}\\
&=& 2^{\frac{d-1}{2}}M_f \int d^{d+1}x\sqrt{g}\int \f{d^dk}{(2\pi)^d}\f{1}{k^d}\int_{-\infty}^{\infty}\f{d\l ~\m(\l)}{\l^2+M_f^2}\times\non
&\times& (ky)^{d+1}\left[K_{i\l-\frac{1}{2}}(ky)K_{-i\l-\frac{1}{2}}(ky)+K_{i\l+\frac{1}{2}}(ky)K_{-i\l+\frac{1}{2}}(ky)\right]\label{trzerotf2}\\
&=& \frac{{\cal V}_{d+1}2^{\frac{d+1}{2}}M_f}{(4\pi)^{(d+1)/2}\G\left(\frac{d+1}{2}\right)}\int_{-\infty}^{\infty}\f{d\l }{\l^2+M_f^2}\frac{\G\left(\frac{d+1}{2}\pm i\l\right)}{\G\left(\frac{1}{2}\pm i\l\right)}.\label{trzerotf3}
\eeqa

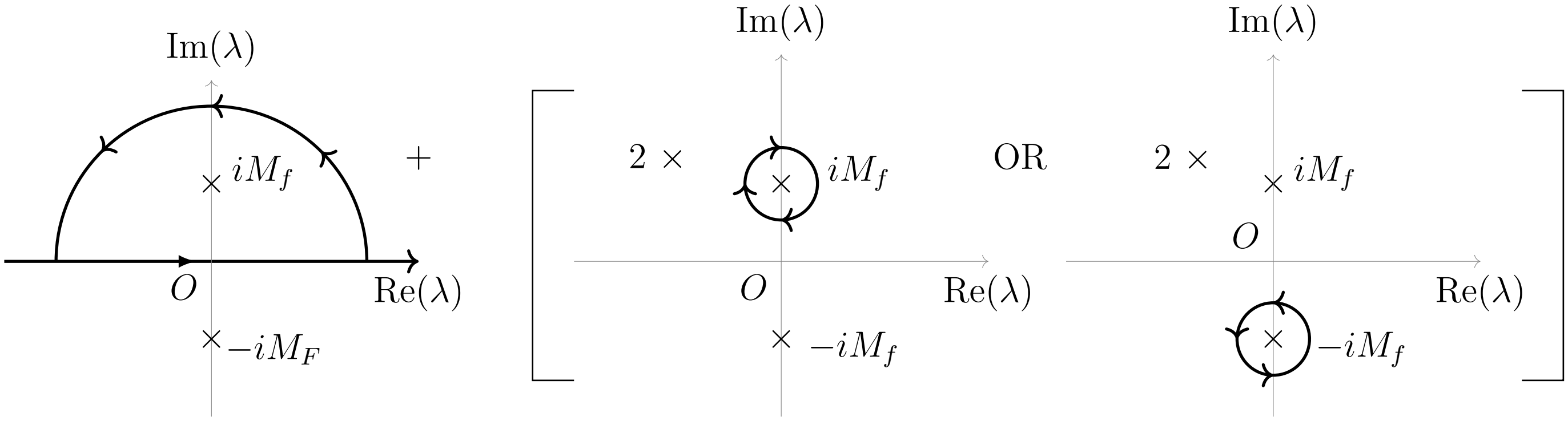
\begin{figure}[h]
\begin{tikzpicture}
  [scale=0.6, line width=1pt,
    decoration={%
      markings,
      mark=at position 0.25 with {\arrow[line width=1pt]{>}},
      mark=at position 0.5 with {\arrow[line width=1pt]{>}},    
      mark=at position 0.75 with {\arrow[line width=1pt]{>}}     
    }   
  ]
  \begin{scope}[xshift=0cm]
  
  \draw [->] (-4,0) -- (4,0) coordinate (xaxis);
  \draw [help lines,->] (0,-3)coordinate(-yaxis) -- (0,3.5) coordinate (yaxis);
  \node  at (0,1.5) {$\times$};
    \node  at (1,1.7) {$iM_f$};
 \draw[-{Latex[length=2mm]},thick]
(-0.8,0) -- (-0.3,0);
  \draw [postaction=decorate] (3,0) arc (0:180:3) ;
 \node [below] at (xaxis) {$\text{Re}(\l)$};
  \node [above] at (yaxis) {$\text{Im}(\l)$};
  \node [below left] {$O$};
  \node  at (0,-1.5) {$\times$};
    \node  at (1.2,-1.7) {$-iM_F$};
    \node at (4,2) {\text{+} };
  \end{scope}

  \begin{scope}[xshift=11cm]
  \draw [help lines,->] (-4,0) -- (4,0) coordinate (xaxis);
  \draw [help lines,->] (0,-3)coordinate(-yaxis) -- (0,4) coordinate (yaxis);
  \node  at (0,1.5) {$\times$};
    \node  at (1.5,1.7) {$iM_f$};
(-0.8,0) -- (-0.3,0);
  \draw [ postaction=decorate] (0.7,1.5) arc (360:0:0.7) ;
  \node [below] at (xaxis) {$\text{Re}(\l)$};
  \node [above] at (yaxis) {$\text{Im}(\l)$};
  \node [below left] {$O$};
  \node  at (0,-1.5) {$\times$};
    \node  at (1.4,-1.7) {$-iM_f$};
     \node at (-2.5,2) {\text{~2} $\times$};
  \end{scope}

  \begin{scope}[xshift=20.5cm]
  \node  at (0,1.5) {$\times$};
    \node  at (1,1.7) {$i M_f$};
  \draw [help lines,->] (-4,0) -- (4,0) coordinate (xaxis);
  \draw [help lines,->] (0,-3)coordinate(-yaxis) -- (0,4) coordinate (yaxis);
  \node  at (0,-1.5) {$\times$};
    \node  at (1.7,-1.7) {$-iM_f$};
(-0.8,0) -- (-0.3,0);
  \draw [postaction=decorate] (0.7,-1.5) arc (0:360:0.7) ;
  \node [below] at (xaxis) {$\text{Re}(\l)$};
  \node [above] at (yaxis) {$\text{Im}(\l)$};
  \node [above left] {$O$};
   \node at (-3.3,2) {\text{OR ~~~~~~~~2} $\times$};
  \end{scope}
  \draw[line width=0.5pt]
 (7.0,-2.3) -- (6.2,-2.3)
  -- (6.2,3.3)
  -- (7.0,3.3);
  \draw[line width=0.5pt]
 (25.3,3.3) -- (26.1,3.3)
  -- (26.1,-2.3)
  -- (25.3,-2.3);
\end{tikzpicture}
 \caption{Contour for prescription 1. $M_f>0$.}
  \label{contour1f}
 \end{figure}

The factor of $2^{\frac{d-1}{2}}$ in the equation (\ref{trzerotf2}) comes from the number of components of $\psi_{\pm}(ky)$ for odd $d$. For even $d$ this factor needs to be replaced by $2^{\frac{d-2}{2}}$.
The result for the trace for standard quantization is obtained by integrating $\l$ over $\mathbb{R}$. For this one can close the contour in the upper half complex $\l$ plane\footnote{The integrand in (\ref{trzerotf3}) in the $\l \to \infty$ goes as $\l^{d-3}$. The contribution from the arc diverges for $d \ge 2$. The final answer for the standard case is an analytically continued result valid for all $d$. We shall use the same continuation in $d$ for the alternate quantization}. For the alternate quantization we instead perform the $\l$ integral as shown in figure \ref{contour1f}. We have the following two sets of poles.
\begin{enumerate}
    \item From the denominator: $\lambda = \pm i M_f$
    \item From the Gamma functions: $\frac{d+1}{2} \pm i\lambda = -n \implies \lambda = \pm i \left( n + \frac{d+1}{2} \right)$
\end{enumerate} 
We now compute the contributions from these poles considering $M_f>0$.

\begin{enumerate}
    \item For the first contour in figure \ref{contour1f} the relevant pole from the denominator is $\l=iM_f$. $(2\pi i)$ times residue from this is
    
    \beqa\label{contour1fres1}
    (2\pi i) \, \text{Res} &=& (2\pi i) \, \frac{1}{2i M_f} \frac{\Gamma\left( \frac{d+1}{2} \pm M_f \right)}{\Gamma\left( \frac{1}{2} \pm M_f \right)}\nonumber\\
    &=& \frac{1}{M_f} \Gamma\left( \frac{d+1}{2} \pm M_f \right) \cos \pi M_f.
    \eeqa
    
The contribution from the second or the third contour in figure \ref{contour1f} is the same as (\ref{contour1fres1}) but with opposite sign.     
 
    \item The set of poles from the Gamma functions relevant for closed contour in the UHP are $\lambda = i \left( n + \frac{d+1}{2} \right)$. The contribution from these is

    \beqa
    (2\pi i) \, \text{Res} &=& (2\pi i) \sum_{n=0}^{\infty} \frac{1}{M_f^2 - \left( \frac{d+1}{2} + n \right)^2} \, \frac{(-i) (-1)^n}{n!} \, \frac{\Gamma(n+d+1)}{\Gamma\left( \frac{1}{2} \pm  \left(n + \frac{d+1}{2}\right) \right)}\non
&=&\frac{\Gamma\left( \frac{d+1}{2} \pm M_f \right)}{M_f} \tan \left(\pi \frac{d}{2}\right)\sin(\pi M_f).    
\eeqa

The infinite series has been summed using the series representation of the Hypergeometric function

\beqa \label{Fseries}
_2F_1(a, b, c, z) = \sum_{n=0}^{\infty} \frac{(a)_n (b)_n}{(c)_n} \frac{z^n}{n!}
\eeqa

where $(a)_n=\Gamma(a+n)/\Gamma(a)$ is the Pochhammer symbol and

\beqa  
  _2F_1(a,b,c,1)=\frac{\Gamma(c)\Gamma(c-b-a)}{\Gamma(c-a)\Gamma(c-b)}.
\eeqa
    
\end{enumerate}

Now clubbing the contributions as shown in figure \ref{contour1f} we get
\beqa\label{odddftr}
\tr \left[ \frac{1}{\slashed{D} + M_f} \right]_A = -\text{sgn}(M_f)\frac{{\cal V}_{d+1} \, 2^{\frac{d+1}{2}} \, }{(4\pi)^{\frac{d+1}{2}}}  \, \frac{\Gamma\left( \frac{d+1}{2} - |M_f| \right) \Gamma\left( \frac{1}{2} - \frac{d}{2} \right)}{\Gamma\left( \frac{1}{2} - \frac{d}{2} - |M_f| \right)}.
\eeqa
$\text{sgn}(M_f)$ takes care of the fact that when $M_f<0$ we can write $M_f=-|M_f|$ and proceed with the residue computation as above. The result for the trace in this case when $d$ is even is

\beqa\label{evendftr}
\tr\left[\frac{1}{\slashed{D}+M}\right]_A&=& -\mbox{sgn}(M_f)\frac{{\cal V}_{d+1}2^{\frac{d}{2}}}{(4\pi)^{\frac{d+1}{2}}}\frac{\G\left(\frac{d+1}{2}-|M_f|\right)\G\left(\frac{1}{2}-\f{d}{2}\right)}{\G\left(\frac{1}{2}-\f{d}{2}-|M_f|\right)}.
\eeqa 

\vspace{1cm}

\subsection{Euclidean AdS: Prescription 2}\label{fpresc2}

In this section we give an alternate contour prescription that reproduces the trace (\ref{odddftr}), (\ref{evendftr}). We begin from equation (\ref{trzerotf1}) for the case of odd $d$. 

We first note that the two terms containing the Bessel functions are equal due to the relation $K_{-\mu}(z)=K_{\mu}(z)$.
We then follow the steps as described in appendix (A) of \cite{Kakkar:2023gzu}. These involve writing

\beqa\label{brel}
K_{i\l-\frac{1}{2}}(ky)= \frac{\pi}{2}\frac{I_{-i\l+\frac{1}{2}}(ky)-I_{i\l-\frac{1}{2}}(ky)}{i \sinh(\pi(\l+\frac{i}{2}))}
= \frac{\pi}{2}\frac{I_{i\l-\frac{1}{2}}(ky)-I_{-i\l+\frac{1}{2}}(ky)}{ \cosh(\pi\l)}
\eeqa
and hence

\beqa\label{kkrel}
K_{-i\l-\frac{1}{2}}(ky)K_{i\l-\frac{1}{2}}(ky)
= \frac{\pi}{2}\frac{K_{-i\l-\frac{1}{2}}(ky)I_{i\l-\frac{1}{2}}(ky)-K_{i\l+\frac{1}{2}}(ky)I_{-i\l+\frac{1}{2}}(ky)}{ \cosh(\pi\l)}.
\eeqa

Next we use the following identitity\footnote{ The identity follows from  \cite{Grad}
\beqa 
\int^{\infty}_{0} J_{\mu+\nu}(2 z \sinh t) \cosh[(\mu-\nu)t]dt&=&\frac{1}{2}[I_{\nu}(z)K_{\mu}(z)+I_{\mu}(z)K_{\nu}(z)]\label{id1}\non
\int^{\infty}_{0}J_{\mu+\nu}(2 z \sinh t) \sinh[(\mu-\nu)t]dt&=&\frac{1}{2}[I_{\nu}(z)K_{\mu}(z)-I_{\mu}(z)K_{\nu}(z)]\label{id2}.\nonumber
\eeqa
}

\beqa\label{fbrel}
\int^{\infty}_{0}J_{\mu+\nu}(2 z \sinh t) \exp{((\mu-\nu)t)}dt=I_{\nu}(z)K_{\mu}(z)
\eeqa

we write the first of the two terms in (\ref{kkrel}) as 
\beqa
\frac{\pi}{2}\frac{1}{\cosh(\pi\l)}[K_{-i\l-\frac{1}{2}}(ky)I_{i\l-\frac{1}{2}}(ky)]=\frac{\pi}{2}\frac{1}{\cosh(\pi\l)}\int^{\infty}_{0}J_{-1}(2ky \sinh t)\exp[-2 i \l t].
\eeqa

Further using the property for the Bessel functions $J_{-\mu}(z)=(-1)^{\mu}J_{\mu}(z)$ for $\mu\in \mathbb{Z}
$, this first term in (\ref{kkrel}), gives the following contribution to the trace 

\beqa
&&-2^{\frac{d-1}{2}}M_f \int d^{d+1}x\sqrt{g}\int \f{d^dk}{(2\pi)^d}\f{1}{k^d}\int^{\infty}_{-\infty} \frac{d \l \mu(\l) M_f}{\l^{2}+M_f^{2}}\frac{\pi}{2} (\cosh \pi \l)^{-1}\non
&\times& (ky)^{d+1} \int^{\infty}_{0} J^{}_{1}(2 k y \sinh t) \exp[-2 i \l t] dt.\label{1stterm}
\eeqa

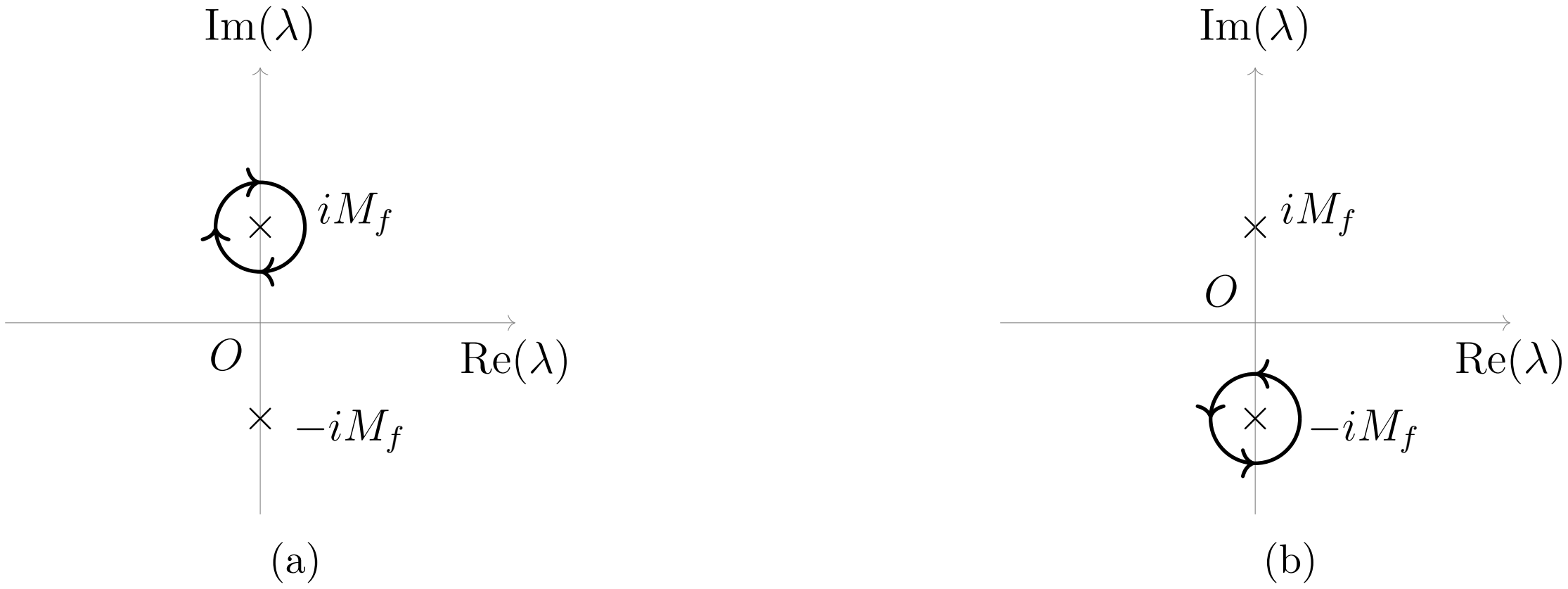
\begin{figure}[t]
\centering
\begin{subfigure}{0.48\linewidth}
  \centering
  \begin{tikzpicture}
    [scale=0.6, line width=1pt,
      decoration={%
        markings,
        mark=at position 0.25 with {\arrow[line width=1pt]{>}},
        mark=at position 0.5 with {\arrow[line width=1pt]{>}},    
        mark=at position 0.75 with {\arrow[line width=1pt]{>}}     
      }   
    ]

    \begin{scope}[xshift=0cm]
      \draw [help lines,->] (-4,0) -- (4,0) coordinate (xaxis);
      \draw [help lines,->] (0,-3) coordinate(-yaxis) -- (0,4) coordinate (yaxis);
      \node at (0,1.5) {$\times$};
      \node at (1.5,1.7) {$iM_f$};
      \draw [postaction=decorate] (0.7,1.5) arc (360:0:0.7);
      \node [below] at (xaxis) {$\text{Re}(\l)$};
      \node [above] at (yaxis) {$\text{Im}(\l)$};
      \node [below left] at (0,0) {$O$};
      \node at (0,-1.5) {$\times$};
      \node at (1.4,-1.7) {$-iM_f$};
    \end{scope}
  \end{tikzpicture}
  \caption{}
  \label{contour2fa}
\end{subfigure}%
\hfill
\begin{subfigure}{0.48\linewidth}
  \centering
  \begin{tikzpicture}
    [scale=0.6, line width=1pt,
      decoration={%
        markings,
        mark=at position 0.25 with {\arrow[line width=1pt]{>}},
        mark=at position 0.5 with {\arrow[line width=1pt]{>}},    
        mark=at position 0.75 with {\arrow[line width=1pt]{>}}     
      }   
    ]

    \begin{scope}[xshift=0cm]
      \node at (0,1.5) {$\times$};
      \node at (1,1.7) {$i M_f$};
      \draw [help lines,->] (-4,0) -- (4,0) coordinate (xaxis);
      \draw [help lines,->] (0,-3) coordinate(-yaxis) -- (0,4) coordinate (yaxis);
      \node at (0,-1.5) {$\times$};
      \node at (1.7,-1.7) {$-iM_f$};
      \draw [postaction=decorate] (0.7,-1.5) arc (0:360:0.7);
      \node [below] at (xaxis) {$\text{Re}(\l)$};
      \node [above] at (yaxis) {$\text{Im}(\l)$};
      \node [above left] at (0,0) {$O$};
    \end{scope}
  \end{tikzpicture}
  \caption{}
  \label{contour2fb}
\end{subfigure}

\caption{Contours for prescription 2. $M_f>0$.}
\label{contour2f}
\end{figure}

For the standard quantization we perform the $\l$ integral in the lower half plane with the pole at $\l=-i M_f$ with $M_f>0$. This gives the same result for the integral over $\mathbb{R}$ as the integral over the arc vanishes. For the alternate quantization we use the contours for the $\l$ integral shown in figure \ref{contour2f}. For the above term (\ref{1stterm}) we use the contour in figure (\ref{contour2fa}) which for  $M_f>0$ gives

\beqa
&&2^{\frac{d-1}{2}}M_f \times \frac{1}{2}\int d^{d+1}x\sqrt{g}\int \f{d^dk}{(2\pi)^d}\f{1}{k^d} (ky)^{d+1} \int^{\infty}_{0} J^{}_{1}(2 k y \sinh t) \exp[2 M_f t] dt\label{1sttermtr1}\\
&=&2^{\frac{d-1}{2}}M_f \times \frac{1}{2}\int d^{d+1}x\sqrt{g}\int \f{d^dk}{(2\pi)^d}\f{1}{k^d} (ky)^{d+1} K^{}_{\frac{1}{2}+M_f}(ky)I^{}_{\frac{1}{2}-M_f}(ky)\label{1sttermtr}.
\eeqa

At this point we note the following for the integand of the $t$ integral as $t \to \infty$:

\[ J^{}_{1}(2 k y \sinh t)\exp[2 M_f t] \sim  -\sqrt{\frac{2}{\pi k y}}e^{(2M_f-1/2)t}\cos\left(k y e^{t}+\pi/4\right)
\]

Thus the necessary condition for convergence of the integral is $M_f<1/4$. For $M_f>1/4$ the answer in (\ref{1sttermtr}) in terms of the modifies Bessel functions should be thought of as analytically continued result\footnote{For the standard quantization, the integrand is of the form $J^{}_{1}(2 k y \sinh t)\exp[-2 M_f t]$ which as $t\to \infty$ goes as $-\sqrt{\frac{2}{\pi k y}}e^{-(2M_f+1/2)t}\cos\left(k y e^{t}+\pi/4\right)$ which converges for all $M_f>0$. }.  

Returning now to the computation of the trace, for the case $M_f<0$ we write $M_f=-|M_f|$ and repeat the above steps. Next performing the $k$ and the $x$ integrals in (\ref{1sttermtr}) we have

\beqa
&&2^{(d-1)/2} {\cal V}^{}_{d+1}  \left(\frac{2 \pi^{d/2}}{\Gamma(d/2) (2 \pi)^{d}}\right)\times \non
&&\mbox{sgn}(M_f) \f{1}{2}\left[2^{d-1}\Gamma\left(1+\frac{d}{2}\right) \Gamma\left(\left(\frac{d+1}{2}\right)+|M_f|\right) {}_{2}F^{}_{1R}\left(\frac{d+2}{2},\frac{d+1}{2}-|M_f|,\frac{3}{2}-|M_f|,1\right)\right].\non
\eeqa

The above expression can be simplified using the following relations
\beqa
^{}_{2}F^{}_{1R}(a,b,c,1)=\frac{\Gamma(c-b-a)}{\Gamma(c-a)\Gamma(c-b)}~~~~~\mbox{and}~~~~~\Gamma(1-d/2)=\frac{2^{d}\sqrt{\pi}\Gamma(1-d)}{\Gamma(\frac{1}{2}-\frac{d}{2})}.
\eeqa
This gives the first contribution to the trace as

\beqa
-2^{(d-1)/2}\times\f{1}{2}\times\mbox{sgn}(M_f) \frac{{\cal V}^{}_{d+1}}{(4\pi)^{(d+1)/2}}\frac{\Gamma(\frac{d+1}{2}-|M_f|)\Gamma(\frac{1}{2}-\frac{d}{2})}{\Gamma(\frac{1}{2}-\frac{d}{2}-|M_f|)}.
\eeqa
Similarly for the second term in (\ref{kkrel}) we write using (\ref{fbrel})

\beqa
-\frac{\pi}{2}\frac{1}{\cosh(\pi\l)}[K_{i\l+\frac{1}{2}}(ky)I_{-i\l+\frac{1}{2}}(ky)]=-\frac{\pi}{2}\frac{1}{\cosh(\pi\l)}\int^{\infty}_{0}J_{1}(2ky \sinh t)\exp[2 i \l t].
\eeqa

For the computation of the trace we perform the lambda integral using the contour in figure (\ref{contour2fb}). Thus including all the contributions we arrive at the final expressions for trace  which are given by eq (\ref{odddftr}) and eq (\ref{evendftr}). 

\subsection{Thermal AdS}\label{presth}

The basic setup for the spectral representation of the trace  is same as that for the standard quantization discussed elaborately in \cite{Kakkar:2023gzu}. Here we discuss the difference in the contour prescription for the $\lambda$ integral for alternate quantization and thereby derive the result for the partition function. For completeness, we begin with some essential details from \cite{Kakkar:2023gzu}. 

Define, 

\beqa\label{qeigenf}
\Psi_{\vec{k},\l}(x)=\f{1}{\cal N}\sum_{n=-\infty}^{\infty}{\cal R}(\g^n)~\psi_{\vec{k},\l}(\g^n x)
\eeqa
where $\g^{n}\in \mathbb{Z}$. ${\cal N}$ is a normalization constant which regularizes the sum \footnote{${\cal N}$ is equal to $|\mathbb{Z}|$ which being infinite will be assumed to be regularized using some scheme.}. $\psi_{\vec{k},\l}(\g^n x)$ are eigenfunctions on $\mathbb{H}^{d+1}$ (\ref{eigenf}). ${\cal R}(\g^n)$ is a one dimensional representation of the group $\mathbb{Z}$ and can be written as ${\cal R}(\g^n)=e^{2\pi ina}$ with $a=1$ for bosons and $a=\f{1}{2}$ for fermions.  $\Psi_{\vec{k},\l}(x)$ by construction are eigenfunctions on the quotient space which satisfy
$\Psi_{\vec{k},\l}(\g x)=-\Psi_{\vec{k},\l}(x)$.

Considering first the case of thermal AdS$_3$ which is $\mathbb{H}^3/\mathbb{Z}$ with the metric 
\beqa
ds^2=\f{L^2}{y^2}\left(dy^2+dzd\bar{z}\right)
\eeqa
The action of $\g^{n}$ on the coordinates is written as as,

\beqa
\g^n(y,z)=(e^{-n\beta}y, e^{2\pi in\tau}z) ~~~~\mbox{where}~~~~\tau=\frac{1}{2\pi}(\theta+i\beta).
\eeqa
In terms of real coordinates $z=x_1+ix_2$, the action of the group element on the real coordinates $\vec{x}=(x_1,x_2)$ can be written as, 

\beqa\label{realtf}
\g^n \vec{x}=\left(e^{-n\beta}(x_1 \cos n\theta-x_2\sin n\theta),e^{-n\beta}(x_1 \sin n\theta+x_2\cos n\theta)\right).
\eeqa

In three dimensions the normalization for $\psi_{\vec{k},\l}(\vec{x},y)$ is worked out as follows,
\beqa\label{normtf}
&&\int d^{3}x\sqrt{g}~\psi^{\dagger}_{\vec{k},\l}(\g^n x)\psi_{\vec{k}^{\prime},\l^{\prime}}(\g^{n^{\prime}}x)\\\nonumber
&=& \int d^{3}x\sqrt{g}~(ke^{-n\beta}y)^{3/2}(k^{\prime}e^{-n^{\prime}\beta}y)^{3/2}e^{-i\vec{k}.(\g^n \vec{x})}e^{i\vec{k}^{\prime}.(\g^{n^{\prime}} \vec{x})}\times\non
&\times&\left[K_{-i\l-\f{1}{2}}(k e^{-n\beta}y)K_{i\lp-\f{1}{2}}(k^{\prime} e^{-n^{\prime}\beta}y)+K_{-i\l+\f{1}{2}}(k e^{-n\beta}y)K_{i\lp+\f{1}{2}}(k^{\prime} e^{-n^{\prime}\beta}y)\right]
\label{normtf1}\\\nonumber
&=&\int dy~(ke^{-n\beta})^{3/2}(k^{\prime}e^{-n^{\prime}\beta})^{3/2}(2\pi)^2\d^2(\g^n \vec{k}-\g^{n^{\prime}} \vec{k}^{\prime})\times\non
&\times&\left[K_{-i\l-\f{1}{2}}(k e^{-n\beta}y)K_{i\lp-\f{1}{2}}(k^{\prime} e^{-n^{\prime}\beta}y)+K_{-i\l+\f{1}{2}}(k e^{-n\beta}y)K_{i\lp+\f{1}{2}}(k^{\prime} e^{-n^{\prime}\beta}y)\right]\label{normtf2}\\
&=&(ke^{-(n-n^{\prime})\b})^2(2\pi)^2\d^2(\g^{n-n^{\prime}} \vec{k}-\vec{k}^{\prime})\d(\l-\l^{\prime})/\m(\l).\label{normtf3}
\eeqa

In equation (\ref{normtf1}), the integration over $\vec{x}$ leads to the delta function which is then rewritten using the identity
\beqa\label{di1f}
\d^2(\g^n \vec{k}-\g^{n^{\prime}} \vec{k}^{\prime})=e^{2n^{\prime}\b}\d^2(\g^{(n-n^{\prime})} \vec{k}-\vec{k}^{\prime}).
\eeqa

The action of $\g^{n}$ on $\vec{k}$ is defined as,

\[
\g^n \vec{k}=\left(e^{-n\beta}(k_1 \cos n\theta+k_2\sin n\theta),e^{-n\beta}(k_2 \cos n\theta-k_1\sin n\theta)\right)
\]
so that $|\g^n \vec{k}|=e^{-n\b}k$. 

The trace (\ref{trf}) for thermal AdS$_3$ can now be computed noting the fact that  $\psi_{\vec{k},\l}(\g^n x)$ for $n\ne 0$ are also eigenfunctions of the Dirac operator with eigenvalues $\pm i\l$. Our starting point is equation (2.28) of \cite{Kakkar:2023gzu} for AdS$_3$.
\beqa
&&\tr\left[\frac{1}{\slashed{D}+M_f}\right]_S=\frac{1}{{\cal N}^2}\sum_{n,n^{\prime}} \int d^{3}x\sqrt{g}\int \f{d^2k}{(2\pi)^2}\f{1}{k^2}\int_{-\infty}^{\infty}\f{d\l ~\m(\l)}{i\l+M_f}\Psi^{\dagger}_{\vec{k},\l}(\vec{x},y)\Psi_{\vec{k},\l}(\vec{x},y)\\
&=&\frac{2}{{\cal N}}\sum_{n}(-1)^n\f{e^{-3n\beta/2}}{|1-e^{2\pi i n\t}|^2} \int_0^{\infty} \f{dy}{y}~\int_{-\infty}^{\infty} \f{d\l~\m(\l)M_f}{\l^2 +M_f^2}\non
&\times& \int\frac{d^2k}{(2\pi)^2} (ky)\left[K_{-i\l-\f{1}{2}}(k e^{-n\beta}y)K_{i\l-\f{1}{2}}(k y)+K_{-i\l+\f{1}{2}}(k e^{-n\beta}y)K_{i\l+\f{1}{2}}(k y)\right](2\pi)^2\d^2(\vec{k}).\non\label{line2f}
\eeqa  

The $k$ integral involves a delta function. We thus take the $k \to 0$ limit of the integrand. There are oscillatory $k$ dependent terms which go to zero because of the factor $(ky)$ multiplying the Bessel products. The $k$-independent terms in the expansions of the product of Bessel functions give the following result for the r.h.s of (\ref{line2f}) after the $k$-integral

\beqa\label{kint}
&&\frac{1}{\mathcal{N}} \sum_{n} (-1)^n \frac{e^{-3n\beta/2}}{|1 - e^{2\pi i n \tau}|^2} \int_0^{\infty} \frac{dy}{y}  \int \frac{d\lambda \, \mu(\lambda) M_f}{\lambda^2 + M_f^2} \left[ \left(e^{-n\beta}\right)^{-\f{1}{2} - i\lambda} + \left(e^{-n\beta}\right)^{-\f{1}{2} + i\lambda} \right] \, \Gamma\left(\frac{1}{2} \pm i\lambda\right) \non
& = & \frac{1}{\mathcal{N}} \sum_{n} (-1)^n \frac{e^{-3n\beta/2}}{|1 - e^{2\pi i n \tau}|^2} \int_0^{\infty} \frac{dy}{y}  \frac{1}{\pi} \int \left[ \frac{d\lambda \, M_f}{\lambda^2 + M_f^2} \right] \times \left[ \underbrace{\left(e^{-n\beta}\right)^{-\frac{1}{2} - i\lambda}}_{\mbox{\tiny{Contour}}~ (\ref{contour2fb})} + \underbrace{\left(e^{-n\beta}\right)^{-\frac{1}{2} + i\lambda}}_{\mbox{\tiny{Contour}}~ (\ref{contour2fa})} \right].
\eeqa

We have simplified the expression in the second line by using the expression for $\mu(\l)$ from (\ref{measuremu1}). This is the point of departure from the computation of the trace for standard quantization. We perform the $\l$ integral using the contours of figure \ref{contour2f} as shown in the expressions.

We would like to note the following. The first and second exponential terms arise in the $k \to 0$ from the first and second products of the Bessel functions in (\ref{line2f}). While at zero temperature these are split into two terms each in terms of $K_{\m}(z)I_{\n}(z^{\prime})$ which are integrated as per contours mentioned in section (\ref{fpresc2}), the contour prescription proposed here for the corresponding terms at finite temperature are different. They are infact tied to the contours for the standard quantization. Whenever the standard (quantization) contour is closed in the UHP, the corresponding alternate (quantization) contour needs to be chosen in the the LHP and vice versa.

Finally noting that for $M_f<0$ we can write $M_f=-|M_f|$ and performing the $\l$ contour integral gives,

\beqa
\tr\left[\frac{1}{\slashed{D}+M_f}\right]_A&=&-\frac{2}{{\cal N}}\sum_{n}(-1)^n\mbox{sgn}(M_f)\f{e^{-n\beta(1-|M_f|)}}{|1-e^{2\pi i n\t}|^2} \int_0^{\infty} \f{dy}{y}\\
&=& -2\b\sum_{n}(-1)^n\mbox{sgn}(M_f)\f{e^{-n\beta(1-|M_f|)}}{|1-e^{2\pi i n\t}|^2}~.
\eeqa

The contour change for the trace computation for alternate boundary condition from the standard boundary condition ultimately changes $|M_f| \to -|M_f|$ or $\D_+=1+|M_f| \to \D_-=1-|M_f|$.
The final form of the trace for AdS$_3$ is obtained by identifying the range of $y$, $[0,\infty)$ as infinite number copies of the fundamental region: 
$e^{-\b}\le y \le 1$, such that

\beqa\label{yint}
\int_0^{\infty} \f{dy}{y}=\sum_{m=-\infty}^{\infty}\int_{e^{-(m+1)\b}}^{e^{-m\b}} \f{dy}{y}
={\cal N}\b~.
\eeqa 

The one-loop partition function can now be written as 

\beqa\label{finalp3f}
\log Z_{A}(\t)&=&-\int_{M_f}^{\infty}\tr\left[\frac{1}{\slashed{D}+M}\right]_N dM\label{paVf}\\
&=&2\sum_{n=1}^{\infty}\f{(-1)^{n}}{n}\f{e^{-n\beta(1-|M_f|)}}{|1-e^{2\pi i n\t}|^2}\label{rhsp3f}\\  
&=& -2\sum_{k=0}^{\infty}(k+1)\log\left(1+e^{-\b(\D_{-}+k)}\right)~~~~~~~\mbox{for $\th=0$}.
\eeqa

Following a similar analysis as described above and using the computations for standard quantization in \cite{Kakkar:2023gzu}
we have for general $d$ dimensions

\beqa\label{finalp3fd}
\log Z_A(\t)&=&2^{d/2}\sum_{n=1}^{\infty}\f{(-1)^{n}}{n}e^{n\beta |M_f|}\prod\limits^{d/2}_{i=1}\f{ e^{-n\beta}}{|1-e^{2\pi i n\t_i}|^2}~~~~~\mbox{for even $d$}~,\label{rhsp3fd}\\  
&=&2^{(d+1)/2}\sum_{n=1}^{\infty}\f{(-1)^{n}}{n}\f{ e^{n\beta(|M_f|-1/2)}}{|1-e^{-n \b}|}\prod^{(d-1)/2}_{i=1}\f{ e^{-n\beta}}{|1-e^{2\pi i n\t_i}|^2}~.\label{rhsp3fdd}
\eeqa

For $\th=0$ we can write  (see details in section 3.2)  

\beqa\label{logz}
\log Z_A(\t)= -2^{\cal D}\sum_{k=0}^{\infty}g(k,d)\log\left(1+e^{-\b(\Delta_{-}+k)}\right)~~~~\mbox{where~~ $g(k,d)=\f{(d+k-1)!}{k!(d-1)!}$}.\label{degen}
\eeqa
where ${\cal D}=d/2$ or  ${\cal D}=(d+1)/2$ for even or odd $d$ respectively and $\D_{-}=d/2-|M_f|$.

 \subsection{Trace from the two-point function}\label{tr2pt}
The computation of partition functions in the previous sections does not directly involve the implementation of boundary conditions
for the fermion. It is observed that the results from different contours for the $\lambda$ integral correspond to those expected for standard or alternate quantization. The purpose of this section is to give a different derivation that is tied to the boundary conditions from the begining. The results obtained here indeed match with those found in the previous section.

 We  begin with the-two point function for fermions in AdS to arrive at the partition function. As reviewed in appendix \ref{appG} the fermion two-point function 
 $\langle \psi(x_1)\bar{\psi}(x_2) \rangle = G_\psi(x_1, x_2)$ satisfies the following differential equation
 
\begin{equation}
(\slashed{D} + M_f)G_\psi(x_1, x_2) = -\delta^{d+1}(x_1 - x_2).
\end{equation}
Out of the two possible solutions to the above, the first or the standard one has in its boundary spectrum a leading boundary fermion of dimension $d/2 + |M_f|$ with the following two-point function

\begin{equation}
\begin{aligned}
G_{\psi}(x_1, x_2) &= \frac{-\Gamma\left(\frac{d+1}{2} + |M_f|\right)}{\Gamma\left(\frac{1}{2} + |m|\right) 2 \pi^{\frac{d}{2}}} \left[ \frac{\Gamma_a x_{12}^a}{\sqrt{y_1 y_2}} \frac{(4 + \zeta)^{1-\frac{d+1}{2}}}{\zeta^{|M_f|+\frac{1}{2}}} {}_2F_1\left(1 + |M_f| - \frac{d+1}{2}, 1 + |M_f|, 1 + 2|M_f|, -\frac{4}{\zeta}\right) \right. \\
&\quad \left. - \operatorname{sgn}(M_f) \frac{\Gamma_y \Gamma_a (\bar{x}_{12})^a}{\sqrt{y_1 y_2}} \frac{1}{\zeta^{|M_f|} (4 + \zeta)^{\frac{d+1}{2}}} {}_2F_1\left(1 + |M_f| - \frac{d+1}{2}, |M_f|, 1 + 2|M_f|, -\frac{4}{\zeta}\right) \right].
\end{aligned}
\end{equation}
This standard quantization is allowed for all values of mass and satisfies the boundary condition $\Gamma_y G_{\Psi}(x_1, x_2)|_{y_1 \to 0} = -\operatorname{sgn}(M_f) G_{\Psi}(x_1, x_2)|_{y_1 \to 0}$.
The second possible boundary fall-off has a leading boundary spinor with dimension $d/2 - |M_f|$. This, known as the alternative quantization, is only unitary for $|M_f| < 1/2$ and the corresponding two-point function is

\begin{equation}
\begin{aligned}
G_\psi(x_1, x_2) =& \frac{-\Gamma\left(\frac{d+1}{2} - |M_f|\right)}{\Gamma\left(\frac{1}{2} - |M_f|\right) 2\pi^{\frac{d}{2}}} \left[ \frac{\Gamma_a x_{12}^a}{\sqrt{y_1 y_2}} \frac{(4 + \zeta)^{1-\frac{d+1}{2}}}{\zeta^{-|M_f|+\frac{1}{2}}} {}_2F_1\left(1 - |M_f| - \frac{d+1}{2}, 1 - |M_f|, 1 - 2|M_f|, -\frac{4}{\zeta}\right) \right. \\
&\left. + \operatorname{sgn}(M_f) \frac{\Gamma_y \Gamma_a (\bar{x}_{12})^a}{\sqrt{y_1 y_2}} \frac{1}{\zeta^{-|M_f|} (4 + \zeta)^{\frac{d+1}{2}}} {}_2F_1\left(1 - |M_f| - \frac{d+1}{2}, -|M_f|, 1 - 2|M_f|, -\frac{4}{\zeta}\right) \right].
\end{aligned}
\end{equation}
This satisfies the boundary condition $\Gamma_y G_\psi(x_1, x_2)|_{y_1 \to 0} = \operatorname{sgn}(M_f) G_\psi(x_1, x_2)|_{y_1 \to 0}$. The invariant distance $\zeta$ appearing in the expressions above is given by

\begin{equation}
\zeta = \frac{z_{12}^2 + y_{12}^2}{y_1 y_2}.
\end{equation}

We now compute the partition functions at zero and finite temperature using the two-point functions discussed above. To compute the one-loop partition function we need to take the coincident-point limit and trace over the two-point function. For simplicity we work with the case where the angular potential $\th=0$.\\

\noindent
\textbf{Euclidean AdS:}\\
\noindent
For Euclidean AdS the one-loop partition function is written in terms of the coincident point two-point function as

\begin{equation}
\frac{\partial \log Z^{(1)}}{\partial M_f} = \int_{\mathbb{H}^{d+1}} d^{d+1} x \sqrt{g} ~\text{tr}_{\text{spinor}} ~ \big[G_\psi(x,x) \big]
\end{equation}

 Further as we need to take the spinor traces, we notice that $\text{tr }\Gamma_a x_{12}^a = 0$ while
$\text{tr }\G_0 \Gamma_a \bar{x}_{12}^a = c_d \bar{x}_{12}^0~\text{, where } c_d = 2^{\mathcal{D}}$. Thus only the second term in the propagators for both the boundary conditions contributes to the partition function and the corresponding hypergeomtric function can be written using the connection formula as

\beqa
&&{}_2F_1\left(
1\pm|M_f|-\frac{d+1}{2},\,\pm|M_f|,\,1\pm 2|M_f|,\,-\frac{4}{\zeta}
\right)\nonumber\\
&=&
\frac{\Gamma(1\pm 2|M_f|)\Gamma\left(\frac{d+1}{2}-1\right)}
{\Gamma(\pm |M_f|)\Gamma\left(\pm |M_f|+\frac{d+1}{2}\right)}
\left(\frac{4}{\zeta}\right)^{\frac{d+1}{2}-1\mp|M_f|}
{}_2F_1\left(
1\pm |M_f|-\frac{d+1}{2},
1\mp |M_f|-\frac{d+1}{2},
2-\frac{d}{2},
-\frac{\zeta}{4}
\right)\nonumber
\\
&+&
\frac{\Gamma(1\pm 2|M_f|)\Gamma\left(1-\frac{d+1}{2}\right)}
{\Gamma\left(1\pm |M_f|-\frac{d+1}{2}\right)\Gamma(1 \pm |M_f|)}
\left(\frac{4}{\zeta}\right)^{\mp |M_f|}
{}_2F_1\left(\pm 
|M_f|,\mp|M_f|,
\frac{d+1}{2},
-\frac{\zeta}{4}
\right).
\eeqa

The invariant distance $\zeta \rightarrow 0$ for a coincident-point bulk to bulk propagator in Euclidean AdS. This allows us to write

\beqa
&&\text{tr}_{\text{spinor}}[G_\psi(x,x)]_{S,A}\nonumber\\
&=&\mp\text{sgn}(M_f)\f{2^{\mathcal{D}}~\G(\f{d+1}{2}\pm |M_f|)}{\G(\f{1}{2}\pm|M_f|)\pi^{\f{d}{2}}}\f{1}{\zeta^{\pm|M_f|}(4+\zeta)^{\f{d+1}{2}}}\left[\frac{\Gamma(1\pm 2|M_f|)\Gamma\left(\frac{d+1}{2}-1\right)}
{\Gamma(\pm |M_f|)\Gamma\left(\pm |M_f|+\frac{d+1}{2}\right)}
\left(\frac{4}{\zeta}\right)^{\frac{d+1}{2}-1\mp|M_f|}\right.
\nonumber
\\
&+&
\left.\frac{\Gamma(1\pm 2|M_f|)\Gamma\left(1-\frac{d}{2}\right)}
{\Gamma\left(1\pm |M_f|-\frac{d}{2}\right)\Gamma(1 \pm |M_f|)}
\left(\frac{4}{\zeta}\right)^{\mp |M_f|}
\right].
\eeqa

The finite, regularized coincident-point contribution, after dropping the power divergence in the first term by analytically continuing in $d$, then gives us

\beqa
-\frac{\partial \log Z^{(1)}_{S,A}}{\partial M_f}=\tr\left[\frac{1}{\slashed{D}+M_f}\right]_{S,A}&=& \pm\mbox{sgn}(M_f)\frac{{\cal V}_{d+1}2^{\mathcal{D}}}{(4\pi)^{\frac{d+1}{2}}}\frac{\G\left(\frac{d+1}{2}\pm|M_f|\right)\G\left(\frac{1}{2}-\f{d}{2}\right)}{\G\left(\frac{1}{2}-\f{d}{2}\pm|M_f|\right)}.
\eeqa 
where $\mathcal{D}$ is defined below eq (\ref{logz}). The upper and the lower signs in the above expressions are for standard and alternate boundary conditions respectively matching the results in \cite{Kakkar:2023gzu} and equation \ref{evendftr}. \\

\noindent
\textbf{Thermal AdS:}\\
\noindent
For thermal AdS, we first illustrate the computation of the partition function for AdS$_3$ followed by AdS$_2$ and then generalize this to higher dimensions. Since the action of $\g^n$ on the coordinates in AdS$_3$ is written as

\begin{align}
    \g^n(y, z) &= \left( e^{-n\beta}y, \, e^{2\pi i n \tau}z \right)~~~~,~~~~
    \tau = \frac{1}{2\pi} (\theta + i\beta) &\qquad  \quad 
\end{align}

The thermal coincident point two-point function can be constructed using the method of images and the Euclidean two-point function as

\begin{equation}
\frac{\partial \log Z}{\partial M_f} = \int_{\mathbb{H}^3/ \mathbb{Z}} d^{d+1} x \sqrt{g} ~\text{tr}_{\text{spinor}} ~\bigg[ \sum_{n \neq 0} (-1)^n G_\psi(x_, \g^n x) \bigg]
\end{equation}

We first evaluate the one-loop partition function for the standard boundary condition and then show how we can obtain the alternative boundary condition result. At this point we again note the $n\rightarrow -n$ symmetry of the expression which yields a factor of 2 while converting the sum to that over $n \geq 1$. Let us denote the two bulk points in the embedding coordinates, as related to the Poincare coordinates, as $P= (y, z)~\text{and}~ Q= (y', z')$. Then the invariant distance between them becomes

 \beqa
    \zeta = (P - Q)^2 = -2 - 2P.Q = \frac{(y - y')^2 + |z - z'|^2}{yy'}.
\eeqa

We here consider the simpler case when $\theta = 0$ and thus $2\pi i n \tau = -n\beta$ allowing us to write $\g^n(y, z) = \left( e^{-n\beta}y, \, e^{-n\beta}z \right)$.
For thermal AdS$_3$ we evaluate the invariant distance between $P$ and $Q = \g^n P $ as

\begin{align}
 \zeta_n = \frac{(1 - q)^2 (y^2 + |z|^2)}{q ~ y^2} = 4 \sinh^2\left(\frac{n\beta}{2}\right)\left(1+\f{|z|^2}{y^2}\right)
\end{align}
where $q=e^{-n\b}$. As already mentioned, to build the partition function we need to take the spinor traces, thus again only the second term in the propagator contributes to the partition function whose contribution to the trace we can now write as

\beqa
\text{tr }\big[ G_\psi(x, \g^n x)\big] = - 2~\text{sgn}(M_f) ~c_d \, \mathcal{C} \,  \cosh\left(\frac{n\beta}{2}\right) h(\zeta_n) 
\eeqa
where we have defined the following

\begin{align}
\mathcal{C} &= \frac{\Gamma\left(\frac{3}{2}+|M_f|\right)}{2\pi\,\Gamma\left(\frac{1}{2}+|M_f|\right)} = \frac{2|M_f|+1}{4\pi} \nonumber\\
h(\zeta_n) &= \zeta_n^{-|M_f|} (4+\zeta_n)^{-3/2} \, {}_2F_1\left(|M_f|-\frac{1}{2}, |M_f|, 2|M_f|+1, -\frac{4}{\zeta_n}\right) \nonumber\\
\frac{\bar{x}_{12}^0}{\sqrt{y_1 y_2}} &= -\frac{1+q}{\sqrt{q}} =-2\cosh\left(\frac{n\beta}{2}\right).
\end{align}

We now make use of the Pfaff transformation of the hypergeometric function

\beqa
{}_2F_1(a,b,c,z) = (1-z)^{-b} \, {}_2F_1\left(c-a, b, c, \frac{z}{z-1}\right)
\eeqa
to write

\beqa
h(\zeta_n)=(4+\zeta_n)^{-|M_f|-\f{3}{2}} {}_2F_1\left(|M_f|,|M_f|+\f{3}{2},2|M_f|+1,\f{4}{4+\zeta_n}\right).
\eeqa
This can further be expanded as a series using the definition of the hypergeometric function in eq \ref{Fseries}
\beqa
h(\zeta_n)=\sum_{k \geq 0}d_k ~(4+\zeta_n)^{-|M_f|-\f{3}{2}-k} ~~,~~d_k=\f{4^k (|M_f|)_k(|M_f|+\f{3}{2})_k}{(2|M_f|+1)_k ~k!}.
\eeqa

 We now need to do the volume integral which we perform in the Poincar\'e coordinates, as the series can now be integrated term by term, as below
 
\beqa
\int_{\mathbb{H}^3/\mathbb{Z}}d^{d+1}x~\sqrt{g}~\text{tr}[G(x,\g^n x)]&=&-2\text{sgn}(M_f) ~c_d~\mathcal{C}\cosh\left(\f{n\b}{2}\right)\int_{e^{-\beta}}^{1} \frac{dy}{y} \int d^2 t~ h(t)\nonumber\\
&=&-2\text{sgn}(M_f) ~c_d~\mathcal{C}\cosh\left(\f{n\b}{2}\right)\f{\pi\b}{\zeta_0}\int_{\zeta_0}^{\infty} d\zeta_n ~ h(\zeta_n)
\eeqa
where $\frac{|z|^2}{y^2} = t^2$ with $\zeta_n=4\sinh^2(\f{n\b}{2})(1+t^2)$ and $\zeta_0=4\sinh^2(\f{n\b}{2})$. The $y$ integral in the above has done as before in eq (\ref{yint}) while the $\zeta$ gives the following $k$th term

\beqa
d_k\int_{\zeta_0}^{\infty}(4+\zeta_n)^{-p}d\zeta_n &=&d_k~\f{\left(2\cosh (\f{n\b}{2})\right)^{-1-2|M_f|-2k}}{|M_f|+\f{1}{2}+k}.
\eeqa

Now we may write

\beqa
\f{1}{|M_f|+\f{1}{2}+k}=\f{1}{|M_f|+\f{1}{2}}\f{(|M_f|+\f{1}{2})_k}{(|M_f|+\f{3}{2})_k},
\eeqa
as this cancels a Gamma function factor from $d_k$ to give a new series with $d_k'$ defined by

\beqa
d_k'=d_k\times \f{(|M_f|+\f{1}{2})_k}{(|M_f|+\f{3}{2})_k}=\f{4^k (|M_f|)_k(|M_f|+\f{1}{2})_k}{(2|M_f|+1)_k ~k!}.
\eeqa

The sum over $k$ can then be performed again to write

\beqa
\sum_k d'_k\int_{\zeta_0}^{\infty}(4+\zeta_n)^{-p}~d\zeta_n
&=&\f{\left(2\cosh (\f{n\b}{2})\right)^{-1-2|M_f|-2k}}{|M_f|+\f{1}{2}} {}_2F_1\left(|M_f|,|M_f|+\f{1}{2},2|M_f|+1,\f{1}{\cosh^2 \left(\f{n\b}{2}\right)}\right)\nonumber\\
\eeqa
where in the second line we have written the new series as a new hypergeometric function. We now use the quadratic reduction formula

\beqa
{}_2F_1\left(a, a+\frac{1}{2}, 2a+1, x\right) = \left( \frac{2}{1+\sqrt{1-x}} \right)^{2a}
\eeqa
to finally write the $\zeta_n$ integral as

\beqa
\int_{\zeta_{0}}^{\infty} h(\zeta_n) d\zeta_n = \frac{e^{-|M_f|n\beta}}{(2|M_f|+1) \cosh\left(\frac{n\beta}{2}\right)}.
\eeqa
Therefore collecting all contributions we have

\begin{equation}
\int_{\mathbb{H}^3/\mathbb{Z}} d^3x \sqrt{g} \text{ tr } \big[G_{\psi}(x,\g^nx)\big] = \text{sgn}(M_f)~\beta~ \frac{e^{-|M_f|n\beta}}{4\sinh^2\left(\frac{n\beta}{2}\right)}
\end{equation}

To find the one-loop partition function we thus write

\begin{equation}
\f{\partial\log Z_S(\t)}{\partial M_f } = \sum_{n \ge 1} 2~ \text{ sgn}(M_f)~\beta \, \frac{e^{-n\beta(1+|M_f|)} (-1)^n}{(1 - e^{-n\beta})^2} 
\end{equation}
and finally integrating this we have the result for the standard boundary condition \cite{Kakkar:2023gzu}

\begin{equation}
\log Z_S(\t) = -2 \sum_{n \ge 1} \frac{(-1)^n e^{-n\beta(1+|M_f|)}}{n (1 - e^{-n\beta})^2}
\end{equation}

To compute the alternative boundary condition result for the one-loop partition function we note the following definitions instead

\beqa
\mathcal{C}' &=& \frac{\Gamma\left(\frac{3}{2} - |M_f|\right)}{\Gamma\left(\frac{1}{2} - |M_f|\right) 2\pi} = \frac{1}{2\pi}\left( \frac{1 - 2|M_f|}{2} \right)\nonumber\\
h(\zeta_n) &=& \zeta_n^{-|M_f|} (4+\zeta_n)^{-3/2} \, {}_2F_1\left( -|M_f|-\frac{1}{2}, -|M_f|, 1-2|M_f|, -\frac{4}{\zeta_n} \right)
\eeqa
Thus we now have from the Pfaff transform

\beqa
h(\zeta_n)=(4+\zeta_n)^{|M_f|-\f{3}{2}} {}_2F_1\left(-|M_f|,-|M_f|+\f{3}{2},-2|M_f|+1,\f{4}{4+\zeta_n}\right)
\eeqa
allowing us to instead write the series as

\beqa
h(\zeta_n)=\sum_{k \geq 0}d_k (4+\zeta_n)^{|M_f|-\f{3}{2}-k} ~~,~~d_k=\f{4^k (-|M_f|)_k(-|M_f|+\f{3}{2})_k}{(-2|M_f|+1)_k ~k!}
\eeqa

We again need to do the volume integral here which can be done in a similar manner as for the standard boundary condition case discussed previously but we note that in this case the integral over $h_N$ converges only if $|M_f|<\frac{1}{2}$, since $h_N\sim\zeta^{|M_f|-3/2}$ at large $\zeta$. This is again the unitarity bound. Ultimately we get

\beqa
\int_{\zeta_{0}}^{\infty} h(\zeta_n) d\zeta_n = \frac{e^{|M_f|n\beta}}{(-2|M_f|+1) \cosh\left(\frac{n\beta}{2}\right)}
\eeqa
and thus allowing us to write
\beqa
\int_{\mathbb{H}^3/\mathbb{Z}} d^{3} \sqrt{g} \text{ tr }\big[ G_{\psi}(x,\g^nx)\big] = +\text{sgn}(M_f) \frac{e^{-n\beta|M_f|}}{4\sinh^2\left(\frac{n\beta}{2}\right)}
\eeqa
which in turn gives
\beqa
\f{\partial\log Z_A(\t)}{\partial M_f} = -2\beta ~\text{sgn}(M_f) \sum_{n \ge 1} \frac{(-1)^n e^{-n\beta(1+|M_f|)}}{(1 - e^{-n\beta})^2}.
\eeqa

Again integrating we get the following for the alternate quantization

\beqa
\log Z_A(\t) = -2~\text{sgn}(M_f) \sum_{n \ge 1} \frac{(-1)^n e^{-n\beta(1+|M_f|)}}{n(1 - e^{-n\beta})^2}. 
\eeqa
Thus we see that these reproduce our result in \ref{finalp3f} with $\th=0$.

We now do the computation for AdS$_2$ to highlight a few computational differences from AdS$_3$ that will help us to generalize our analysis to higher dimensions. Beginning with the standard quantization we write

\beqa
\int_{\mathbb{H}^2/\mathbb{Z}} \sqrt{g} \text{ tr }\big[ G_{\psi}(x,\g^n x)\big] = -2~\text{sgn}(M_f)~c_d~ \mathcal{C} \cosh\left(\frac{n\beta}{2}\right)\b  \int_{-\infty}^{\infty} dt \, h\big(t\big) 
\eeqa
This integral can then be written as

\beqa
\int_{-\infty}^{\infty} dt \, h\big(\zeta_n(1+t^2)\big) = \frac{1}{\sqrt{\zeta_{0}}} \int_{\zeta_{0}}^{\infty} \frac{h(\zeta_n) \, d\zeta_n}{\sqrt{\zeta - \zeta_{0}}}
\eeqa
with the following definitions now

\beqa
h(\zeta_n) &=& \zeta_n^{-|M_f|} (4+\zeta_n)^{-1} \, {}_2F_1\left( |M_f|, |M_f|, 1+2|M_f|, -\frac{4}{\zeta_n} \right) \nonumber\\
\mathcal{C} &=& \frac{\Gamma(1+|M_f|)}{2\sqrt{\pi} \, \Gamma\left(\frac{1}{2}+|M_f|\right)}
\eeqa

In this case we again make use of the Pfaff transformation of the hypergeometric function to write

\beqa
h(\zeta_n) &=& (4+\zeta_n)^{-|M_f|-1} \, {}_2F_1\left(|M_f|, |M_f|+1, 2|M_f|+1, \frac{4}{\zeta_n}\right)\nonumber\\
&=& \sum_{k \ge 0} d_k \, (4+\zeta_n)^{-|M_f|-1-k} (4)^k ~~,~~
d_k = \frac{(|M_f|)_k (|M_f|+1)_k}{(2|M_f|+1)_k \, k!}
\eeqa

Our integral thus reduces to a Beta integral

\beqa
\int_{\zeta_{0}}^{\infty} \frac{(4+\zeta_n)^{-(1+|M_f|+k)}}{\sqrt{\zeta_n - \zeta_{0}}} \, d\zeta_n&=& (4+\zeta_{n_0})^{\frac{1}{2}-|M_f|-k} B\left(\frac{1}{2}, 1+|M_f|+k-\frac{1}{2}\right)\nonumber\\
&=&\sqrt{\pi}\left(2\cosh \f{n\b}{2}\right)^{-|M_f|-k} \frac{\Gamma(|M_f|+k+1/2)}{\Gamma(1+|M_f|+k)}
\eeqa

The Gamma functions in the corresponding integral in the case of AdS$_3$ simplified as $d$ was even in that case. Next performing the $k$ sum in the new series as before we get

\beqa
\int_{\zeta_{0}}^{\infty} \frac{h(\zeta_n) \, d\zeta_n}{\sqrt{\zeta_n - \zeta_{0}}} = \frac{\sqrt{\pi} \, \Gamma\left(|M_f|+\frac{1}{2}\right)}{\Gamma(|M_f|+1)} \left(2\cosh \f{n\b}{2}\right)^{-1-2|M_f|} \, {}_2F_1\left(|M_f|, |M_f|+\frac{1}{2}, 2|M_f|+1, \frac{1}{\cosh^2 \f{n\b}{2}}\right).\nonumber\\
\eeqa

Now we again use the quadratic formula to get

\beqa
\int_{\zeta_{n_0}}^{\infty} \frac{h(\zeta_n) \, d\zeta_n}{\sqrt{\zeta_n - \zeta_{n_0}}} = \frac{\sqrt{\pi} \, \Gamma\left(|M_f|\frac{1}{2}\right)}{\Gamma(|M_f|+1)} \frac{e^{-2|M_f| \f{n\b}{2}}}{(2\sinh \f{n\b}{2})}
\eeqa
and thus

\begin{align}
\int_{\mathbb{H}^2/\mathbb{Z}} d^2 x\sqrt{g} \text{ tr } \big[G_{\psi}(x,\g^n x)\big] =-\text{sgn}(M_f)\frac{ \, \beta \, e^{-|M_f|n\beta}}{2\sinh\left(\frac{n\beta}{2}\right)}
\end{align}
and can then write, as was also obtained in \cite{Kakkar:2023gzu},

\beqa\label{altt2d}
\f{\partial\log Z_S(\t)}{\partial M_f} = 2\beta ~ \text{sgn}(M_f) \sum_{n \ge 1} \frac{(-1)^n e^{-n\beta\left(\frac{1}{2} + |M_f|\right)}}{1 - e^{-n\beta}}.
\eeqa

Now for the alternate quantization case we have the following definitions

\beqa
\mathcal{C}' &=& \frac{\Gamma(1-|M_f|)}{2\sqrt{\pi} \, \Gamma\left(\frac{1}{2}-|M_f|\right)}\nonumber\\
h(\zeta_n) &=& \zeta_n^{-|M_f|} (4+\zeta_n)^{-1} \, {}_2F_1\left( |M_f|, |M_f|, 1+2|M_f|, -\frac{4}{\zeta_n} \right).
\eeqa

We again note that the convergence condition for the integral is the same as before: the Beta integral needs $\tfrac12-|M_f|+k>0$, which for the alternate quantization ($|M_f|\to-|M_f|$) requires $|M_f|<\tfrac12$, i.e. unitarity. We in this case get

\beqa
\int_{\mathbb{H}^2/\mathbb{Z}}d^2 x \sqrt{g} \text{ tr } \big[G_{\psi}(x,\g^nx)\big] = \text{sgn}(M_f) \,\frac{ \beta \, e^{+n\beta|M_f|}}{2\sinh\left(\frac{n\beta}{2}\right)}
\eeqa
or consequently

\beqa \label{altt2n}
\f{\partial \log Z_N(\t)}{\partial M_f} = -2\beta ~ \text{sgn}(M_f) \sum_{n \ge 1} \frac{(-1)^n e^{-n\beta\left(\frac{1}{2} - |M_f|\right)}}{1 - e^{-n\beta}}
\eeqa

Equations \ref{altt2d} and \ref{altt2n} can be integrated to get the one-loop partition function as

\beqa
\log Z_{S,A}(\t) = \pm 2~\text{sgn}(M_f) \sum_{n \ge 1} \frac{(-1)^n e^{-n\beta(\f{1}{2}\pm|M_f|)}}{n(1 - e^{-n\beta})} 
\eeqa

We now generalize the above computations to higher general $d$ dimensions by noting the following, again first for the standard quantization,

\beqa
\int_{\mathbb{H}^d/\mathbb{Z}} d^{d+1}x\sqrt{g} \text{ tr } \big[G_{\psi}(x,\g^n x)\big]&=& 
\frac{-\Gamma\left(\frac{d}{2} - |M_f|\right)}{\Gamma\left(\frac{1}{2} - |M_f|\right) 2\pi^{\frac{d}{2}}} \, \text{sgn}(M_f) \, c_d \, \left( -2\cosh\left(\frac{n\beta}{2}\right) \right) \nonumber\\
&\times& \int_{-\infty}^{\infty} \b~ dt ~(t^2)^{\frac{d-1}{2}}\, h\big(\zeta_n(1+t^2)\big)\nonumber\\
&=&\frac{-\Gamma\left(\frac{d}{2} - |M_f|\right)}{\Gamma\left(\frac{1}{2} - |M_f|\right) 2\pi^{\frac{d}{2}}} \, \text{sgn}(M_f) \, c_d \, \left( -2\cosh\left(\frac{n\beta}{2}\right) \right)\frac{\beta  \pi^{\frac{d}{2}}}{ \Gamma\left(\frac{d}{2}\right)} \nonumber\\
&\times&\zeta_{0}^{-\f{d}{2}}\int_{\zeta_{0}}^{\infty} (\zeta_n-\zeta_0)^{\frac{d}{2}-1} h(\zeta_n) \, d\zeta_n\nonumber\\
\eeqa
where now

\beqa
h(\zeta_n) = \zeta_n^{-|M_f|} (4+\zeta_n)^{-\f{d+1}{2}} \, {}_2F_1\left( 1+|M_f|-\frac{d+1}{2}, |M_f|, 1+2|M_f|, -\frac{4}{\zeta_n} \right)
\eeqa
which can further be written as

\beqa
h(\zeta_n) &=& \zeta_n^{-|M_f|} (4+\zeta_n)^{-\f{d+1}{2}} \left( \frac{\zeta_n}{4+\zeta_n} \right)^{|M_f|} \, {}_2F_1\left( |M_f|, \frac{d+1}{2}+|M_f|, 2|M_f|+1, \frac{4}{4+\zeta_n} \right)\nonumber\\
&=& \sum_{k \ge 0} d_k \, (4+\zeta_n)^{ -k - |M_f| - \frac{d+1}{2}}~~,~~
d_k = \frac{(|M_f|)_k \, 4^k \left(|M_f|+\frac{d+1}{2}\right)_k}{(1+2|M_f|)_k \, k!}.
\eeqa
The integral again gives a Beta function and summing the new series we get

\beqa
\int_{\mathbb{H}^{d+1}/\mathbb{Z}}d^{d+1}x \sqrt{g} \text{ tr }\big[ G_{\psi}(x,\g^n x)\big] &=& -\text{sgn}(M_f) \,\frac{  c_d ~\Gamma\left(\frac{d}{2}-|M_f|\right)\Gamma\left(|M_f|+\frac{1}{2}\right)\sinh\left(\frac{n\beta}{2}\right)}{2\pi^{\frac{d}{2}}\Gamma\left(|M_f|+\frac{d+1}{2}\right)\cosh\left(\frac{n\beta}{2}\right)(2\sinh \f{n\b}{2})^{1+d}} \nonumber\\
&=& -\text{sgn}(M_f) \,\frac{\,c_d~ \beta \, e^{-n\beta|M_f|}}{2 \left( 2\sinh\left(\frac{n\beta}{2}\right) \right)^{d}}.
\eeqa

This can again also be written for the alternate quantization similar to the previous two cases, within the unitarity bound $|M_f|<\f{1}{2}$, to finally get

\beqa\label{finalp3fd}
\log Z_{S,A}(\t)&=&\pm\text{sgn}(M_f)~2^{\mathcal{D}}~\sum_{n=1}^{\infty}\f{(-1)^{n}}{n}\f{ e^{n\beta(\pm|M_f|-\f{d}{2})}}{(1-e^{-n \b})^d}
\eeqa
thus matching \cite{Kakkar:2023gzu} and eq (\ref{finalp3fd}) for $\theta=0$.

\section{Some properties of the zero and finite temperature traces}\label{proptr}
In this section we study a few properties of the zero and finite temperature traces again setting $L=1$.
\subsection{Zero temperature trace}\label{proptr0}
As found for the standard quantization in \cite{Kakkar:2023gzu} and for the alternate quantization in section 2 the two zero temperature traces are

\begin{equation}
    T_{S} = \text{sgn}(M_f) \mathcal{V}_{d+1}\frac{2^{d+1}}{(4\pi)^{\frac{d+1}{2}}} \frac{\Gamma\left(\frac{d+1}{2} + |M_f|\right) \Gamma\left(\frac{1}{2} - \frac{d}{2}\right)}{\Gamma\left(\frac{1}{2} - \frac{d}{2} + |M_f|\right)}
\end{equation}

\vspace{1em}

\begin{equation}
   T_{A} = -\text{sgn}(M_f) \mathcal{V}_{d+1}\frac{2^{d+1}}{(4\pi)^{\frac{d+1}{2}}} \frac{\Gamma\left(\frac{d+1}{2} - |M_f|\right) \Gamma\left(\frac{1}{2} - \frac{d}{2}\right)}{\Gamma\left(\frac{1}{2} - \frac{d}{2} - M_f\right)}
\end{equation}
where $T_{S/A}$ denote the traces corresponding to the standard and alternate quantizations. The difference of the traces is

\beqa
T_S-T_A=\mathcal{V}_{d+1}~\text{sgn}(M_f)~\f{2^{c_d-1}\cos(|M_f|\pi)\G(\f{d}{2}+\f{1}{2}+|M_f|)\G(\f{d}{2})}{\pi^{\f{d}{2}+1}\G(d)}
\eeqa
We thus note the following key points:
\begin{itemize}
    \item at the unitarity bound $|M_f|=1/2$ thus giving $T_S-T_A=0$ for any fixed $d$.
    \item for $d=2$ as well as $d=1$, the cases for which we study the phases in this paper, the order of substituting $|M_f|=1/2,d=2 ~(\text{or} ~1)$ or $d=2  ~(\text{or} ~1), |M_f|=1/2$ both give $T_S-T_A=0$.
\end{itemize}

 \subsection{Finite temperature series}\label{proptrth}
 In this section we analyse the properties of the finite temperature series for $\th=0$. We begin with the series representation of the partition function
 
\beqa
\log Z_A(\t)&=&2^{\mathcal{D}}\sum_{n=1}^{\infty}\f{(-1)^{n}}{n}\f{ e^{-n\beta(\f{d}{2}-|M_f|)}}{(1-e^{-n\b})^d}
\eeqa
we may write, with $q=e^{-\b}$,

\beqa
\f{1}{(1-q^n)^d}=\sum_{k\geq 0}~g(k,d)~(q^n)^k
\eeqa
where $g(k,d)$ is the degeneracy given by
\beqa
g(k,d)=\f{(k+d-1)!}{k! (d-1)!}
\eeqa
this allows us to write the partition function as

 \beqa\label{zd1}
\log Z_A(\t) &=&\sum_{n=1}^{\infty}~\sum_{k=0}^{\infty}~2^{\mathcal{D}}g(k,d)\f{(-1)^n}{n}~q^{n\left(\f{d}{2}-|M_f|+k\right)}.
\eeqa

Performing the sum over $n$ we finally get the alternate series representation of the partition function
\beqa
\log Z_A(\t) 
&=& 2^{\mathcal{D}}~\sum_{k=0}^{\infty} g(k, d) \log \left( 1 + e^{-\beta(\Delta_- + k)} \right)
\eeqa
where ${\cal D}$ is defined below equation (\ref{logz}). The series convergence, given that $\b>0$, for the first exponential series demands that

\beqa
r=\lim_{n\rightarrow\infty}\left|\f{a_{n+1}}{a_n}  \right| \rightarrow e^{-\f{\b}{L}\left(\f{d}{2}-|M_f|\right)} < 1 \rightarrow |M_f| <\f{d}{2}.
\eeqa

When $\vert{}M_f\vert{} = \frac{d}{2}$, the ratio evaluates to $r = e^0 = 1$, rendering the ratio test inconclusive. To evaluate convergence at this boundary, we apply Leibniz's alternating series test. The absolute general term collapses to

\begin{equation}
 |a_n| = \frac{2^{\mathcal{D}}}{n(1-e^{-n\beta})^d}
\end{equation}
We verify the first condition of Leibniz's theorem by evaluating the limit 

\begin{equation}
\lim_{n \to \infty} |a_n| = \lim_{n \to \infty} ~\frac{2}{n(1-0)^2} = 0
\end{equation}
Next, we need to check the condition of monotonicity. Comparing consecutive terms shows that for large values of $n$
\beqa
\lim_{n\rightarrow\infty}\left|\f{a_{n+1}}{a_n}  \right|=\f{n}{n+1}
\eeqa
thus ensuring that the subsequent terms decay
\begin{equation}
|a_{n+1}| \leq |a_n|.
\end{equation}
Since the sequence is monotonically decreasing and vanishes in the infinite limit, Leibniz's theorem proves that the exponential series converges conditionally exactly at the boundary points $\vert{}M_f\vert{} = \frac{d}{2}$. For any values beyond this bound, the ratio becomes $r > 1$, causing the terms to grow without bound and leading to a divergence. The log series on the other hand dictates the following to be true for its convergence

\beqa
\lim_{k\rightarrow\infty}\left|\f{a_{k+1}}{a_k}  \right| \rightarrow q <1
\eeqa
which again converges everywhere without any extra restrictions unlike the case of scalars or the exponential series. Expanding the binomial expressions simplifies the combinatorial ratio component

\begin{equation}
\lim_{k \to \infty}~ \frac{\binom{k+d}{k+1}}{\binom{k+d-1}{k}}  = \lim_{k \to \infty}~ \frac{k+d}{k+1}=1.
\end{equation}
We also note that the series convergence for standard boundary condition requires that $|M_f|>-\f{d}{2}$ which is always true.

\subsubsection{Rate of convergence of the two fermion series}
To check the convergence profiles of both the series, we examine the behavior of their general terms in the asymptotic limits where the summation indices $n$ and $k$ approach infinity. For the exponential series, as the summation index $n \to \infty$, the thermal factor in the denominator approaches unity as shown below

\begin{equation}
\lim_{n \to \infty} \left(1 - e^{-n\beta}\right)^d\rightarrow 1
\end{equation}
Consequently, the structural behavior of the general term is governed entirely by the numerator. The absolute asymptotic form scales as

\begin{equation}
|a_{n}| \sim \frac{2^\mathcal{D}}{n} \exp\left[-n \beta \left(\frac{d}{2} - \vert{}M_f\vert{}\right)\right]
\end{equation}

\begin{figure}[H] 
\begin{center} 
  \begin{minipage}{0.45\textwidth}%
   \begin{subfigure}[b]{0.9\linewidth}
    \centering
    \includegraphics[width=1\linewidth]{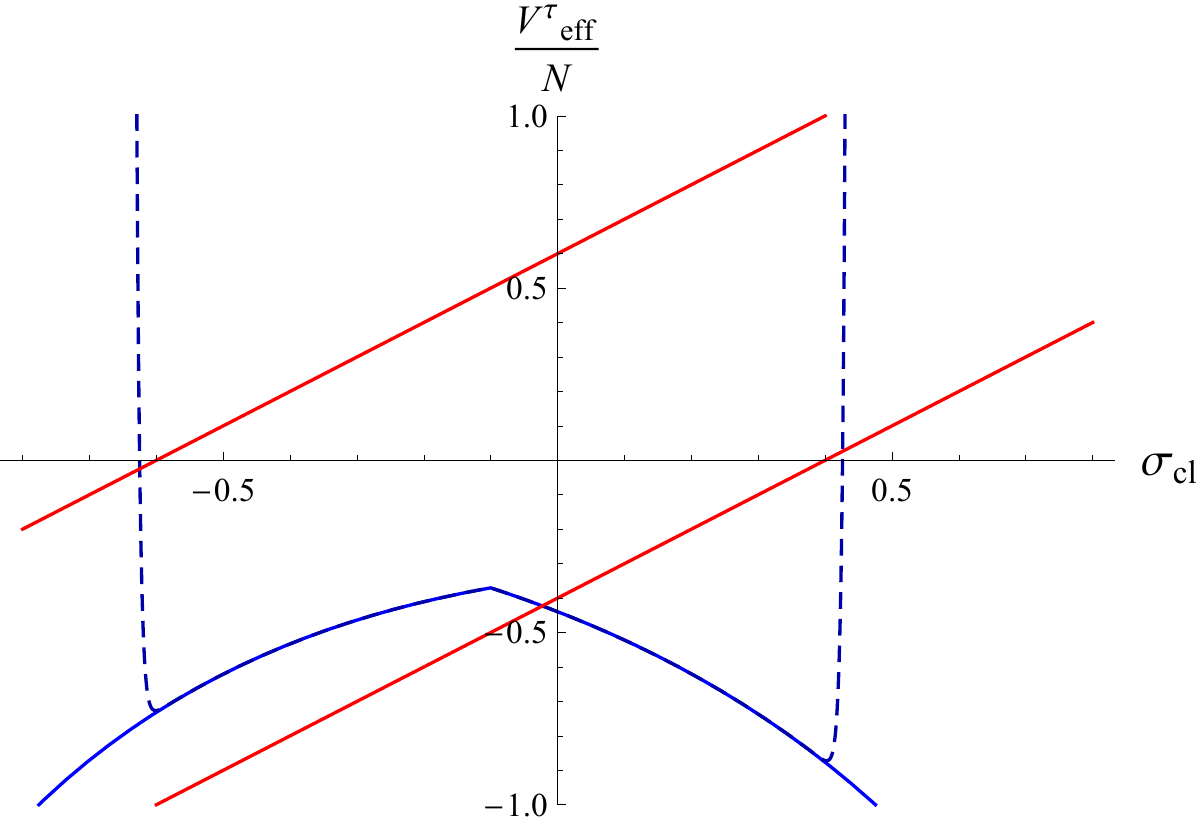} 
    \caption{}
    \label{expvslog1} 
    \vspace{1ex}
  \end{subfigure}
  \end{minipage}
 \begin{minipage}{0.45\textwidth}%
   \begin{subfigure}[b]{0.9\linewidth}
    \centering
    \includegraphics[width=1\linewidth]{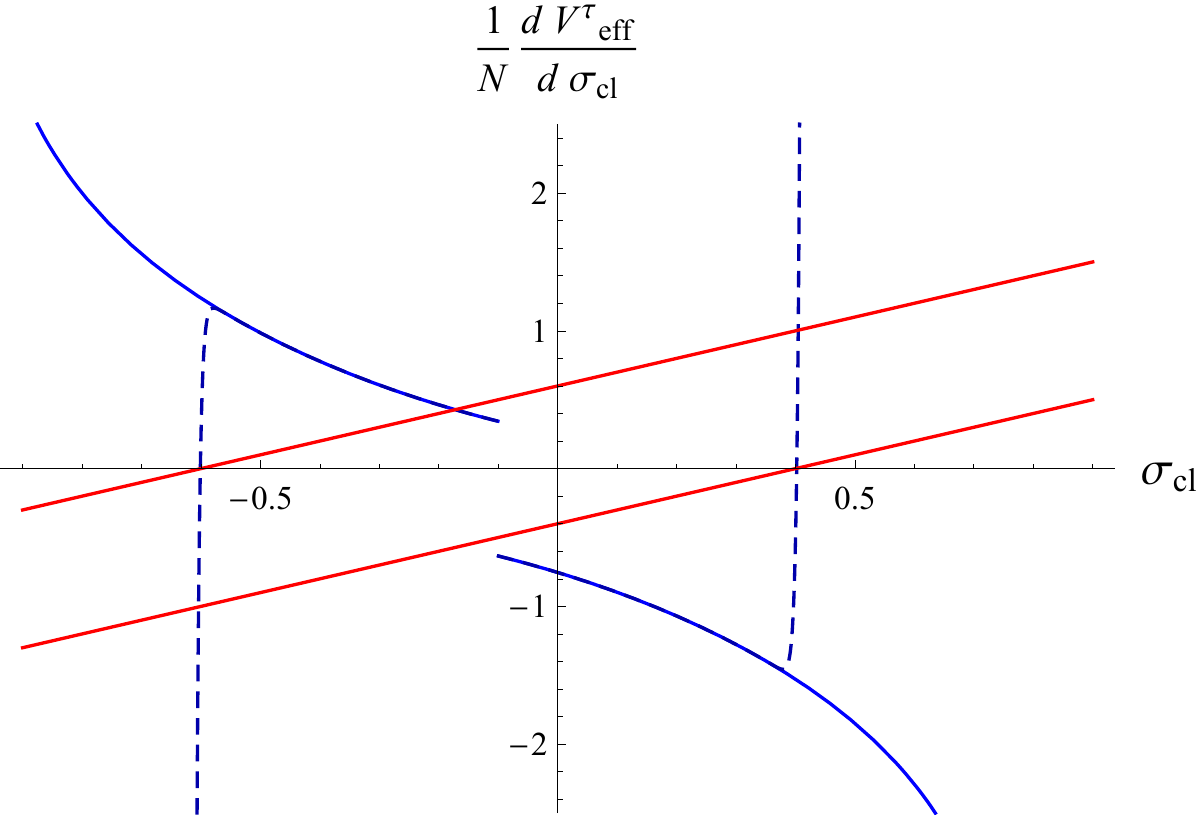} 
    \caption{}
    \label{expvslog2} 
    \vspace{1ex}
  \end{subfigure}
\end{minipage}
  \caption{(a) The effective potential and (b) its derivative for the Gross Neveu model in AdS$_2$ for $\b=2, L=1,m_f=0.1,g=5$. The solid blue line shows the log series while the dashed blue line shows the exponential series. The solid red lines are the unitarity bound. } 
  \label{expvslog} 
  \end{center} 
\end{figure}

The convergence of series depends on an effective factor of $ \beta \left(\frac{d}{2} - \vert{}M_f\vert{}\right)$. As the effective mass increases the value of the decay factor continuously decreases, introducing a sharp bound where the decay rate completely collapses to zero at around $|M_f|\sim \f{d}{2}$.  At the precise value the linear factor is neutralized to zero

\begin{equation}
\exp\left[-n\beta\left(\frac{d}{2} - \frac{d}{2}\right)\right] = 1
\end{equation}
The vertical lines in figure (\ref{expvslog}) indicate this divergence.
This value strips the series of its exponential convergence properties entirely. On the contrary, for the logarithmic series expanding the degeneracy factor as a function of $k$ isolates the leading polynomial growth degree, yielding the asymptotic equivalence

\begin{equation}
g(k, d) = \frac{(k+d-1)(k+d-2)\cdots (k+1)}{(d-1)!} \sim \frac{k^{d-1}}{(d-1)!}
\end{equation}
Concurrently, because $\beta > 0$, the argument inside the logarithmic term decays rapidly toward zero as $k$ increases. Taylor expanding as $\log(1+x)\sim x$ for small arguments yields the trailing exponential contribution

\begin{equation}
\log \left(1 + e^{-\beta(\Delta+k)}\right) \approx e^{-\beta\Delta} e^{-\beta k}
\end{equation}
Combining the polynomial prefactor and the exponential decay factor defines the complete absolute asymptotic form of the log series general term as

\begin{equation}
|a_{k}| \sim \frac{e^{-\beta\Delta}}{(d-1)!} k^{d-1} e^{-\beta k}
\end{equation}

The series thus has an effective exponential decay factor of $ \beta$. Although we have a polynomial growth of degree \(d-1\), this factor is heavily suppressed by the static factorial denominator \((d-1)!\) and is ultimately dominated by the exponential \(e^{-\beta k}\). This asymptotic convergence parameter is also entirely independent of the effective mass \(M_f\) unlike in the previous series. Thus log series outperforms the exponential series everywhere except in a narrow neighborhood around the origin. We shall thus use the log series in our numerical analysis. This contrast between the two series has been shown in figure \ref{expvslog}.

\begin{figure}[H] 
\begin{center} 
  \begin{minipage}{0.45\textwidth}%
   \begin{subfigure}[b]{0.9\linewidth}
    \centering
    \includegraphics[width=1.1\linewidth]{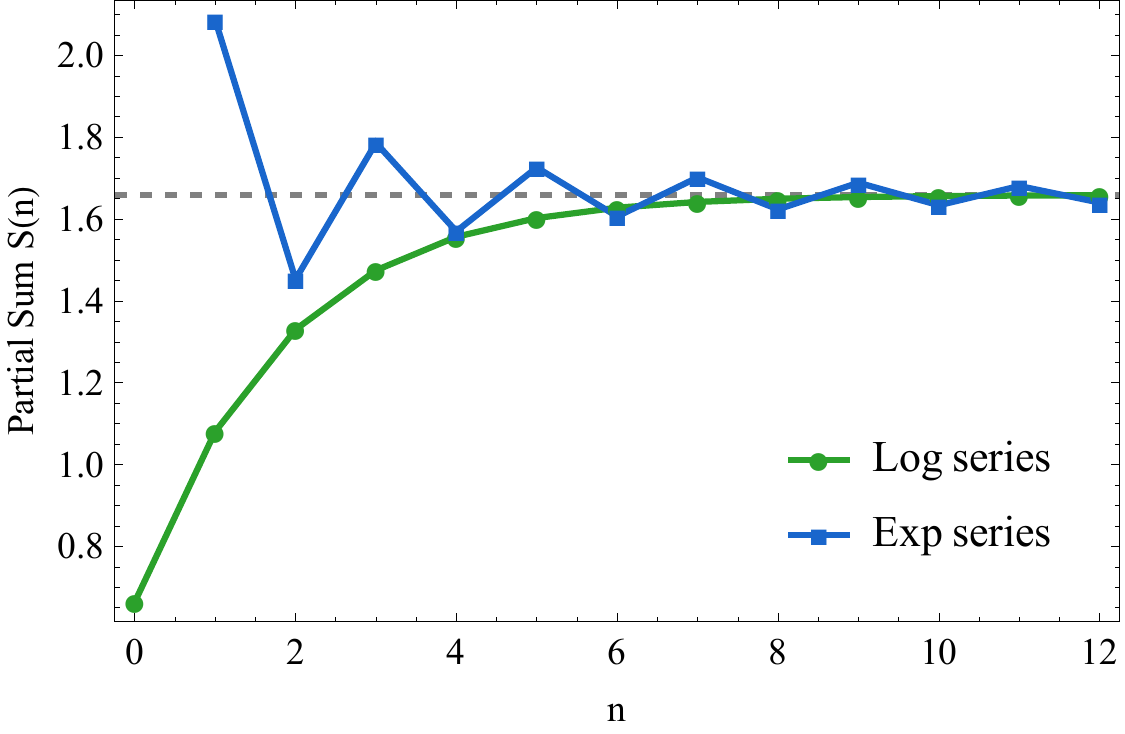} 
    \caption{Convergence of the two series} 
    \label{} 
    \vspace{1ex}
  \end{subfigure}
  \end{minipage}
 \begin{minipage}{0.45\textwidth}%
   \begin{subfigure}[b]{0.9\linewidth}
    \centering
    \includegraphics[width=1.1\linewidth]{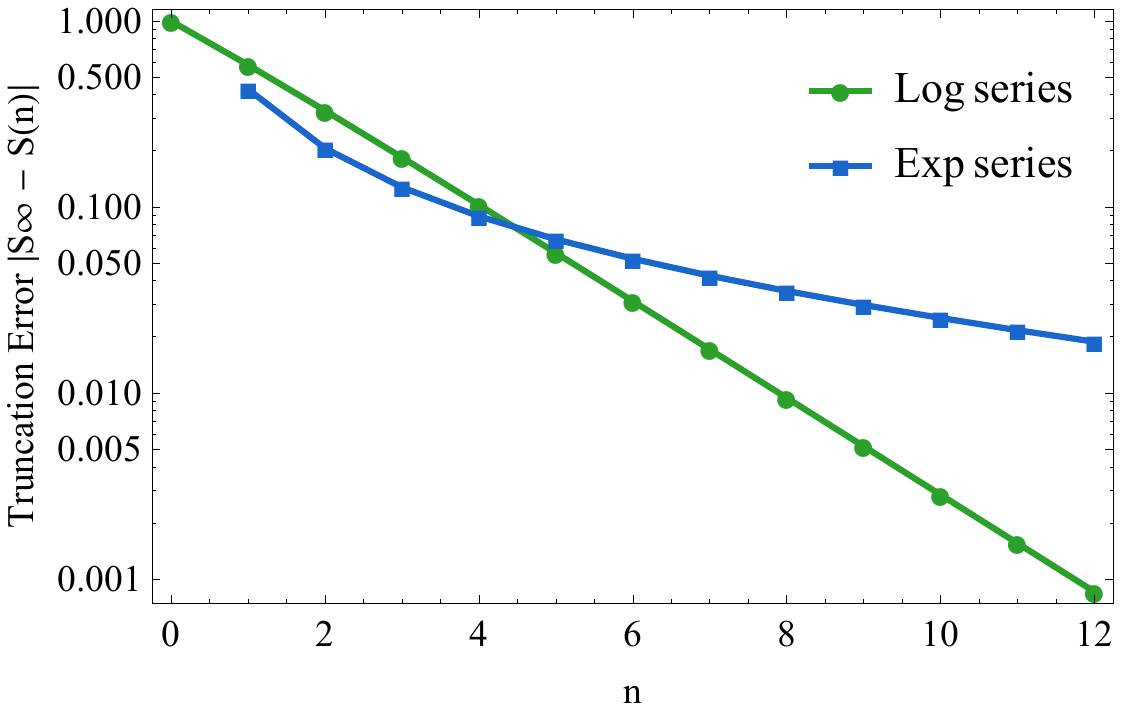} 
    \caption{Error for the two series} 
    \label{} 
    \vspace{1ex}
  \end{subfigure}
\end{minipage}
  \caption{Variation of convergence and error for the Exponential and Log series with $n$ for AdS$_2$ for $\b=0.6, L=1, |M_f|=0.4.$} 
  \label{convergence} 
  \end{center} 
\end{figure}

We also verify numerically a good convergence of the finite temperature series by restricting $n=10$ for both $d=1,2$, thus justifying our truncation of the sum to this number of terms. The log series shows a better convergence and error decay as compared to the exponential series as is depicted in figure \ref{convergence}. The error is computed as $S(\infty)-S(n)$, where $S(\infty)$ is the infinite sum up to machine precision and $S(n)$
the truncated sum (up to $n=10$) actually used in the numerical analysis. The need for truncating the infinite series arises from the fact that repeated computation of $S(\infty)$ to arrive at the phase plot requires a very long time. The other point is that the accuracy obtained from the truncated series is quite good for our analysis.   \\

\section{Gross-Neveu Model}\label{gnphases}

In this section we study the phases of massive Gross-Neveu model using the results of the previous sections for alternate quantization. We begin with the basics of the the Euclidean theory starting with the Lagrangian 

\beqa\label{gn1}
{\cal L}=\bar{\psi}^i\left(\slashed{D}+m_f\right)\psi^i+\f{g}{2N}\left(\bar{\psi}^i\psi^i\right)^2~,~~~~~~~~i=1,\cdots,N
\eeqa

In the large $N$ computation one introduces an auxiliary field $\s(x)$ defines ${\cal L}^{\prime}$ so that

\beqa\label{gn2}
{\cal L}^{\prime}&=&{\cal L}-\f{N}{2g}\left(\s(x)-\f{g}{N} \bar{\psi}^i\psi^i\right)^2\non
&=& \bar{\psi}^i\left(\slashed{D}+m_f+\s(x)\right)\psi^i-\f{N}{2g}\s^2(x)
\eeqa

The equation of motion $\s=(g/N)\bar{\psi}^i\psi^i$ give us back the Lagrangian (\ref{gn1}).
In (\ref{gn2}) we can now integrate over the fields $\psi^i$. We then have

\beqa
Z&=&\int {\cal D}\s{\cal D}\bar{\psi}^i{\cal D}\psi^i\exp\left(-\int d^{d+1}x\sqrt{g}{\cal L}^{\prime}\right)\non
&=& \int {\cal D}\s~\left[\det\left(\slashed{D}+m_f+\s(x)\right)\right]^N\exp\left(\f{N}{2g}\s^2(x)\right).
\eeqa

Writing $\s(x)=\s_{cl}+\d\s(x)$, one gets the following effective potential as a function of $\s_{cl}$ at the leading order in $1/N$

\beqa\label{gnp}
\frac{V_{\text{eff}}}{N} = -\frac{\sigma_{cl}^2}{2g} - \text{tr}\ln (\slashed{D} + M_f), \quad M_f = m_f + \sigma_{cl}
\eeqa

The saddle point equation is

\beqa\label{gns}
\f{1}{N}\f{\pa V_{eff}}{\pa \s_{cl}}=-\f{\s_{cl}}{g}-\mbox{tr}\left[\f{1}{\slashed{D}+M_f}\right]
\eeqa

In the following part of this section we study the forms of the potential (\ref{gnp}) on the $m_f$-$g$ plane both for zero and for finite temperature.

\subsection{AdS$_3$}\label{gnphases3}

Evaluating the fermion trace for $d=2$ from (\ref{evendftr}) yields after putting back factors of $L$ the following expression

\begin{align}
\f{1}{L}\text{tr} \left[ \frac{1}{\slashed{D} + M_f} \right] = 
 \text{sgn}(M_f) \, \frac{{\cal V}_3}{2\pi L^3} \left( M_f^2 L^2- \frac{1}{4} \right)
\end{align}
The difference in the sign of the result for the trace as well as the additional constraint, imposed by the unitarity bound, $|M_f|L >1/2$ leads to various changes compared to the standard quantization, studied in \cite{Kakkar:2023gzu}. We discuss the new phase structure and these changes below. Integrating with respect to $M_f$, the effective potential becomes

\begin{align}\label{gnads3n}
\frac{V_{\text{eff}}}{N} &= -\frac{\sigma_{cl}^2}{2g} - \frac{1}{{\cal V}_3} \int_0^{M_f L} \frac{1}{L}\text{tr}\left[ \frac{1}{\slashed{D} + M_f} \right] d(M_f L) \nonumber \\
&= -\frac{\sigma_{cl}^2}{2g} - \frac{1}{2\pi L^3} \left( \frac{|M_f|^3L^3}{3} - \frac{1}{4} |M_f|L \right)
\end{align}
Taking the derivative with respect to $\sigma_{cl}$ we have the saddle point equation

\begin{equation}
\frac{1}{N} \frac{\partial V_{\text{eff}}}{\partial \sigma_{cl}} = -\frac{\sigma_{cl}}{g} - \frac{\text{sgn}(M_f)}{2\pi L^2} \left( |M_f|^2L^2 - \frac{1}{4} \right)
\end{equation}
We now analyze the two different cases based on the sign of $M_f$.\\
\\
\underline{Case I: Right Branch, $\text{sgn}(M_f) > 0$:}\\

 Setting the derivative of the effective potential to zero for the extremum
\begin{equation}
\frac{\sigma_{cl}}{g} = -\frac{1}{2\pi L^2} \left[ (m_f + \sigma_{cl})^2L^2 - \frac{1}{4} \right]
\end{equation}
Solving this quadratic equation for $\sigma_{cl}$ gives

\begin{align}\label{gnrb}
\sigma_{cl} +m_f= - \frac{\pi}{g} \pm \sqrt{\frac{\pi^2}{g^2} + \frac{2m_f\pi}{g} + \frac{1}{4 L^2}}
\end{align}
Real solutions exist when

\begin{equation}
\frac{\pi^2}{g^2} +\frac{2m_f\pi}{g} + \frac{1}{4 L^2} \ge 0
\end{equation}
We need to satisfy $\text{sgn}(\sigma_{cl} + m_f) > 0$ in (\ref{gnrb}). The negative sign in (\ref{gnrb}) does not satisfy this (since $g>0$).
For the positive sign to satisfy the condition, we require

    \begin{equation}
     \frac{m_f}{g} > -\frac{1}{8\pi L^2}
    \end{equation}
Over and above these conditions, unitarity of the dual CFT requires
$\Delta_-\ge 1/2$ or

\begin{equation}
L|m_f + \sigma_{cl}|_{\text{ext}} \le \frac{1}{2}
\end{equation}
At the extremum (ext) $|m_f + \sigma_{cl}|_{\text{ext}}$ is given by (\ref{gnrb}). Evaluating the bound leads to the condition $m_fL \le \frac{1}{2}$.\\
\\
\underline{Case II: Left Branch, $\text{sgn}(M_f) < 0:$}
\\

\begin{figure}[H] 
\begin{center} 
  \begin{minipage}{0.5\textwidth}%
   \begin{subfigure}[b]{0.8\linewidth}
    \centering
    \includegraphics[width=1.1\linewidth]{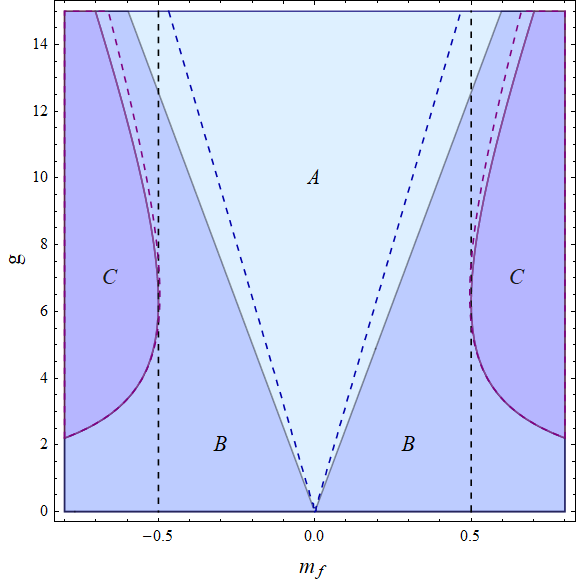} 
    \label{ads2ssmT} 
    \vspace{1ex}
  \end{subfigure}
  \end{minipage}
  \begin{minipage}{0.5\textwidth}%
  \begin{subfigure}[b]{0.5\linewidth}
    \centering
    \includegraphics[width=0.95\linewidth]{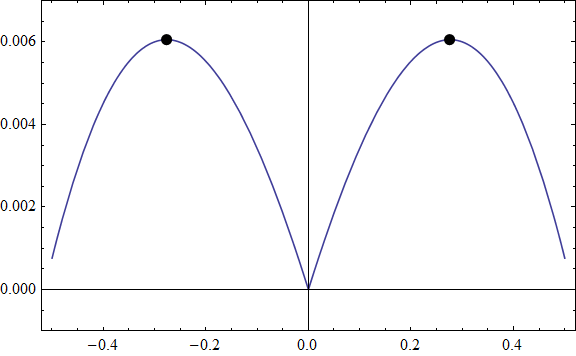} 
    \caption*{$A$: $m_f=0,g=10$} 
    \vspace{1ex}
  \end{subfigure}%
  \begin{subfigure}[b]{0.5\linewidth}
    \centering
    \includegraphics[width=0.95\linewidth]{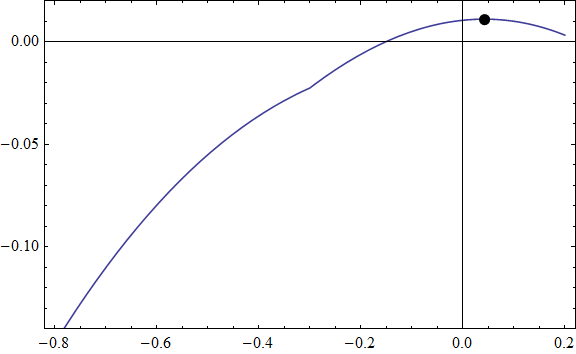} 
    \caption*{$B$: $m_f=0.3,g=2$} 
    \vspace{1ex}
  \end{subfigure} 
  \begin{subfigure}[b]{0.5\linewidth}
    \centering
    \includegraphics[width=0.95\linewidth]{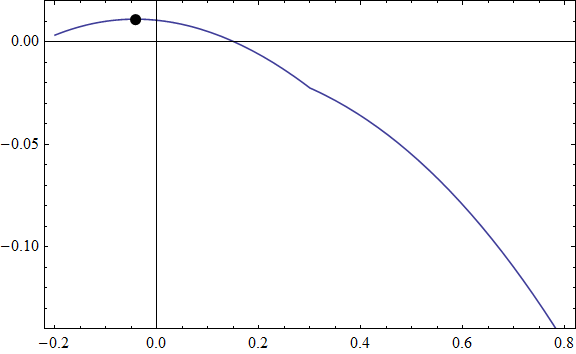} 
    \caption*{$B$: $m_f=-0.3,g=2$} 
  \end{subfigure}
  \begin{subfigure}[b]{0.5\linewidth}
    \centering
    \includegraphics[width=0.95\linewidth]{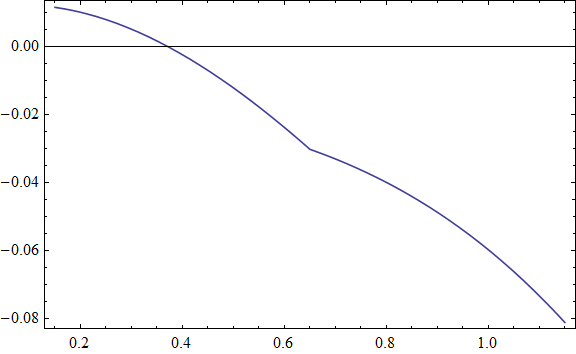} 
   \caption*{$C$: $m_f=0.65,g=7$} 
  \end{subfigure} 
\end{minipage}
  \caption{AdS$_3$: $m_f$ vs $g$ phase plot and corresponding potentials for the alternate boundary condition with $L=1, n=10$. The dashed black line indicates the unitarity bound while the dashed blue and purple lines indicate the shifting of the boundaries between regions $A$-$B$ and $B$-$C$ respectively at $\b=5$ and the $\mathcal{V}_3=-\f{\pi \b}{2L}$.}
  \label{ads3ss1} 
  \end{center} 
\end{figure}

For the left branch, the extremum condition becomes
\begin{equation}
\frac{\sigma_{cl}}{g} = \frac{1}{2\pi L^2} \left[ (m_f + \sigma_{cl})^2L^2 - \frac{1}{4} \right]
\end{equation}
This gives 
\begin{align}\label{gnlb}
\sigma_{cl} + m_f=  \frac{\pi}{g} \pm \sqrt{\frac{\pi^2}{g^2}  - \frac{2m_f\pi}{g} + \frac{1}{4 L^2}}
\end{align}
For the existence of real solutions,
\begin{equation}
\frac{\pi^2}{g^2} -\frac{2m_f\pi}{g} + \frac{1}{4} \ge 0
\end{equation}
Consistency with $(m_f+\sigma_{cl}) < 0$  eliminates the root with the negative sign in (\ref{gnlb}). The root with the positive sign is permissible when 
\begin{equation}
    \frac{m_f}{g} < \frac{1}{8\pi L^2}
\end{equation}    
Further unitarity restricts $m_f \ge -1/2$. Including all these restrictions the various regions along with the potentials are shown in figure \ref{ads3ss1}. 

At finite temperature the effective potential becomes

\beqa
\f{V_{\text{eff}}^\t}{N}=\frac{V_{\text{eff}}^0}{N} +\f{2}{\mathcal{V}_3\ L^3}\sum_{l=0}^{\infty}(k+1)\log\left(1+e^{-\f{\b}{L}(k+1-|M_f|L)}\right)
\eeqa
where $\mathcal{V}_3=-\f{\pi \b}{2L}$, in the cut-off scheme for volume regularization while the dimensional regularization scheme gives $\mathcal{V}_3=-\f{\b}{2L}(1 - \g_E - \log(\pi))>0$ \cite{Kakkar:2022hub}.
We study how the phase boundaries shift at finite temperature. For the negative regularized volume, regions $B$ and $C$ expand while Region $A$ shrinks as depicted in figure \ref{ads3ss1}. (This in contrast to the case of standard quantization discussed in \cite{Kakkar:2023gzu} where Region $A$ instead expanded and $B$ and $C$ shrinks.) The boundaries between the three regions move in the opposite way, thus expanding $A$ and shrinking $B$ and $C$, for the positive regularized volume.
We have truncated the potential plots at the unitarity bound. Although the point of truncation may not be a saddle point but purpose of this truncation is that even if a saddle point appears after this it will not be allowed after this. Here of course in the potential (\ref{gnads3n}) the $|M_f|^3$ term makes the potential unbounded below.  \\

\subsection{AdS$_2$}\label{gnphases2}
We expand the trace (\ref{odddftr}) around  $d = 1$ with $\e=1-d $ to get

    \beqa
\f{1}{\mathcal{V}_2~L}   \text{tr} \left[ \frac{1}{\slashed{D} + M_f} \right]&=&\text{sgn}(M_f)\f{4|M_f|L}{L^2}\left[ \frac{1}{4\pi\varepsilon} - \frac{1}{8\pi} \left( \gamma - \log (2\pi) +\psi^{(0)}\left(|M_f|L\right)+\psi^{(0)}\left(1+|M_f|L\right)\right.\right.\nonumber\\
&+&2\pi\cot(\pi |M_f|L) \bigg) \bigg]
\eeqa
The trace, being UV divergent, is regularized using dimensional regularization. The UV divergences arise from the two-point and the one-point diagrams and we thus add the following counter terms

\beqa
\sigma_{\text{cl}} ~\delta\lambda_1 + \frac{1}{2} \sigma_{\text{cl}}^2 ~\delta\left(\frac{1}{g}\right)
\eeqa
with which we can write

\beqa
\frac{V_{\text{eff}}^0}{N} = -\frac{\sigma^2_{\text{cl}}}{2g} - \frac{1}{\mathcal{V}_2~L} \int_{0}^{M_f L}\text{tr}\left[ \frac{1}{\slashed{D} + M_f} \right] d(M_f L) + \sigma_{\text{cl}} \delta\lambda_1  + \frac{1}{2} \sigma^2_{\text{cl}} \delta\left(\frac{1}{g}\right)
\eeqa
and impose the following renormalization conditions

\beqa
\left. \frac{1}{N} \frac{\partial V_{\text{eff}}^0}{\partial \sigma_{\text{cl}}} \right|_{\sigma_{\text{cl}} = 0} = 0 \quad , \quad \left. \frac{1}{N} \frac{\partial^2 V_{\text{eff}}^0}{\partial \sigma_{\text{cl}}^2} \right|_{\sigma_{\text{cl}} = 0} = -\frac{1}{g}
\eeqa
This gives the following effecive potential at zero temperature

\beqa
\frac{V_{\text{eff}}^0}{N} &=& -\frac{\sigma^2_{\text{cl}}}{2g} + \int_{m_f L}^{M_f L} \frac{4 M_f L}{8\pi L^2} \left[ \psi^{(0)}(|M_f|L) + \psi^{(0)}(1+|M_f|L) + 2\pi \cot(|M_f|L \pi) \right] d(M_f L) \nonumber \\
&-&  \frac{\sigma_{\text{cl}} (m_f L)}{2\pi L} \left( \psi^{(0)}(m_f L) + \psi^{(0)}(1+m_f L) + 2\pi \cot(\pi m_f L) \right) \nonumber \\
&-& \frac{\sigma^2_{\text{cl}}}{4\pi}  \Biggl[ \left( \psi^{(0)}(m_f L) + \psi^{(0)}(1+m_f L) + 2\pi \cot(\pi m_f L) \right) \nonumber\\
&+& (m_f L) \left(  \psi^{(1)}(m_f L) +  \psi^{(1)}(1+m_f L) - 2\pi^2\csc^2(\pi m_f L)  \right) \Biggr]
\eeqa

\begin{figure}[H]
  \centering
  \begin{subfigure}[b]{0.4\textwidth}
    \centering
    \includegraphics[width=\linewidth]{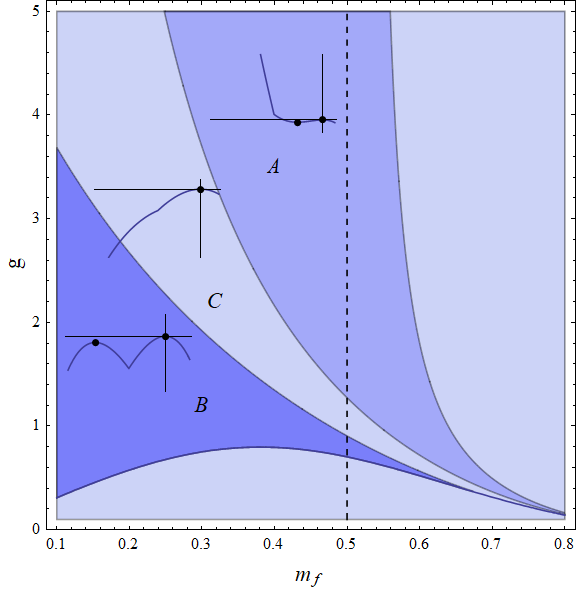}
    \caption{Zero temperature phases on the $m_f-g$ plane}
    \label{ads2zerot}
  \end{subfigure}
  \hfill
  \begin{subfigure}[b]{0.58\textwidth}
    \centering
    \captionsetup{font=small, justification=centering}
    \begin{minipage}[b]{0.48\linewidth}
      \centering
      \includegraphics[width=0.95\linewidth]{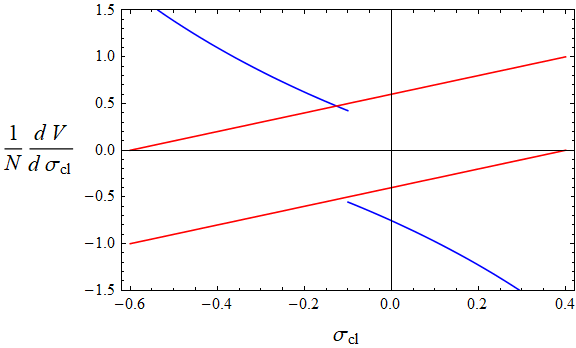}
      \caption*{$AT$: $m_f=0.1,g=1, \b=2$}
    \end{minipage}\hfill
    \begin{minipage}[b]{0.52\linewidth}
      \centering
      \includegraphics[width=0.9\linewidth]{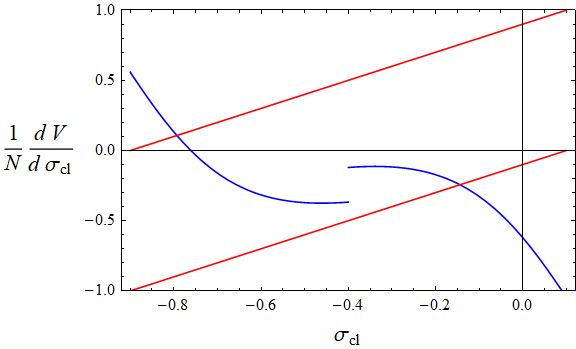}
      \caption*{$BT$: $m_f=0.4,g=4, \b=8$}
    \end{minipage}
    
    \vspace{1ex}
    
    \begin{minipage}[b]{0.48\linewidth}
      \centering
      \includegraphics[width=0.95\linewidth]{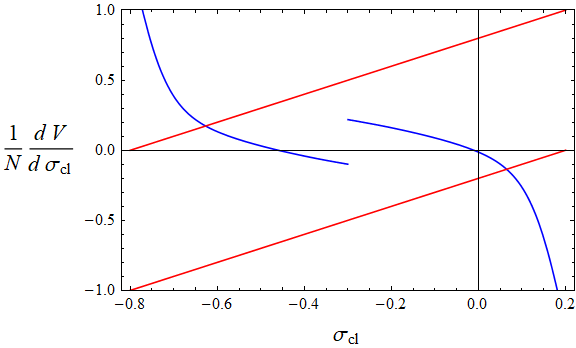}
      \caption*{$CT$: $m_f=0.3,g=1, \b=25$}
    \end{minipage}\hfill
    \begin{minipage}[b]{0.48\linewidth}
      \centering
      \includegraphics[width=0.95\linewidth]{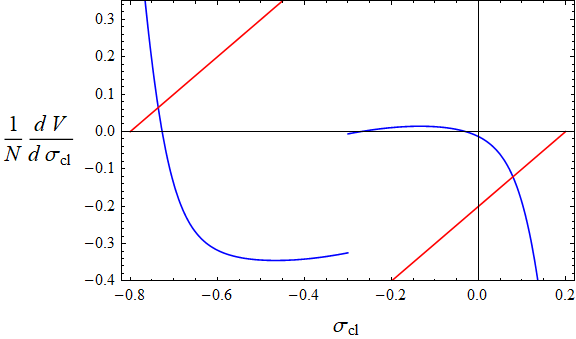}
      \caption*{$DT$: $m_f=0.3,g=4, \b=25$}
    \end{minipage}
    \caption{possible roots at finite temperature}
    \label{ads2finitet}
  \end{subfigure}

  \caption{AdS$_2$: $m_f$ vs $g$ phase plot at zero temperature with $L=1$ and the possiblities of existence of roots for the two branches at finite temperature with $L=1, n=10$. The dashed black line represents the unitarity bound on the $m_f$-$g$ phase plot while the red lines (on the right plots) show the region within the same bound.}
  \label{ads2ss1}
\end{figure}

We observe that $\cot(|M_f|L\pi)$ blows up when $|M_f|L$ is a non-zero integer, however for a massive theory any non-zero integer value is beyond the unitarity bound, $|M_f|L<1/2$ . A further point to note is that since we have set the renormalization condition at $\s_{\text{cl}} = 0, m_f$ cannot be taken to be zero due to infrared divergences. On analysing the effective potential at zero temperature, we get three distinct regions $A$, $B$ and $C$ as shown in figure \ref{ads2ss1}. We describe these regions below.\\

\underline{Case I: Right Branch, $\text{sgn}(M_f) > 0$}\\

The right branch from the saddle point equation has either one or two roots. There is always a root at $\sigma_{\text{cl}}=0$ due to the renormalization condition. The other root appears when at the end point at the discontinuity at $\sigma_{\text{cl}}=-m_f$, $\f{1}{N}\f{\partial V_{\text{eff}}^0}{\partial \sigma_{\text{cl}}}$ has a value less than zero. The additional root appears in region $A$ while the remaining region $C$ has a single root on the right branch in figure (\ref{ads2ss1}). \\

\underline{Case II: Left Branch, $\text{sgn}(M_f) < 0$}\\

The left branch has a root when  $\f{1}{N}\f{\partial V_{\text{eff}}}{\partial \sigma_{\text{cl}}}$ has a value greater than zero at $-(m_fL+1/2)$ and less than zero at the discontinuity i.e $-m_f$. This is depicted a region $B$ in figure \ref{ads2ss1}. This is in contrast to the case of standard quantization where the left minima always existed \cite{Kakkar:2023gzu}. \\
We have truncated the potential plots at the unitarity bound. Although the point of truncation may not be a saddle point but purpose of this truncation is that even if a saddle point appears after this it will not be allowed due to unitarity.\\

At finite temperature the potential is
\beqa
\f{V_{\text{eff}}^\t}{N}=\frac{V_{\text{eff}}^0}{N} -\f{2}{L^2 \left(\f{\b}{L}\right)}\sum_{k=0}^{\infty}\log\left(1+e^{-\f{\b}{L}(k+\f{1}{2}-|M_f|L)}\right)
\eeqa
For non-zero temperatures we have four distinct possibilities $AT$-$DT$ corresponding to weather the right or the left branch can have roots. This we analyse by checking for the existence of the roots of $\f{1}{N}\f{\partial V_{\text{eff}}}{\partial \sigma_{\text{cl}}}$ within the unitarity bound. Numerically it is somewhat tedious to isolate the regions we thus give all the different possible scenarios  as  shown in figure \ref{ads2ss1}. At finite temperature too the potentials are inverted until they diverge whenever $\cot(|M_f|L\pi)$ blows up at non-zero integer values of $|M_f|$. These integer points are beyond the unitarity bound.

\section{Discussion}\label{disc}

In this paper, we evaluated the one-loop partition functions for fermions with alternate quantization in Euclidean and thermal AdS$_{d+1}$. To this end, we extended the proposal for scalars in \cite{Bishwakarma:2026xhq} to fermions, whereby the computation of the partition functions involves an analytic continuation from $\D_+$, corresponding to standard quantization, to $\D_-$, corresponding to alternate quantization. We showed that this continuation can be implemented by modifying the contour prescription for the integral over the eigenvalues of the Dirac operator, relative to that used in \cite{Kakkar:2023gzu} for standard quantization. We further substantiated our results by independently evaluating the partition functions using the Green's functions corresponding to the two quantization schemes, both in Euclidean and thermal AdS$_{d+1}$. The agreement between the partition functions obtained using the contour prescription and those computed independently from the corresponding two-point functions provides a nontrivial consistency check of our prescription. A deeper understanding of the origin of this contour prescription, however, calls for a more detailed analysis of the underlying spectral problem and its relation to the boundary conditions. 

We next applied our results for the partition functions to study the phase structure of Gross--Neveu models in AdS with alternate boundary conditions. Taking into account the constraints imposed by the unitarity bounds for the alternate quantization, we found essential differences from the phase structure obtained with standard boundary conditions. The most striking feature is that the effective potential is unbounded from below. This raises a natural question concerning the true ground state of the theory. We expect that an analysis of double-trace deformations \cite{Witten:2001ua}-\cite{Hartman:2006dy} in the $\D_{-}$ theory could shed light on this question. Another interesting direction is to explore the role of the microcanonical ensemble in studying the theory with alternate quantization. In particular, given the instabilities encountered in the canonical ensemble description, it would be worthwhile to examine whether the microcanonical ensemble provides a more suitable framework for understanding the phase structure of the theory.

We leave these investigations for future work.

\vspace{5.5mm}
\noindent
{\bf Acknowledgements :}
\\ 
Biki Bishwakarma acknowledges the support and financial assistance of the University Grants Commission (UGC), Government of India, through the UGC Senior Research Fellowship (SRF) scheme with Ref. No.: 231610072781. Astha Kakkar acknowledges the support and financial assistance of Council of Scientific and Industrial Research (CSIR), Government of India through the CSIR Research Associateship scheme. S.S. thanks Vidyasagar University, for the Personal Research Grant 2025-2026.

\appendix

\section{Review of the fermion two-point function}\label{appG}
 We review the computation of the fermion two-point function $\langle \psi(x_1)\bar{\psi}(x_2) \rangle = G_\psi(x_1, x_2)$ following \cite{Giombi:2021cnr} and \cite{Mueck:1999efk}. The two-point function satisfies the following differential equation
 
\begin{equation}
(\slashed{D} + M_f)G_\psi(x_1, x_2) = -\delta^{d+1}(x_1 - x_2).
\end{equation}
To solve it, we proceed in the Poincar\'e coordinates and begin with the following ansatz \cite{Giombi:2021cnr}, \cite{Mueck:1999efk}, \cite{Basu:2006ti}

\begin{equation}
G_{\psi}(x_1, x_2) = \left( -\frac{\Gamma_y \Gamma_a (\bar{x}_1 - x_2)^a}{\sqrt{y_1 y_2}} \frac{\alpha(\zeta)}{\sqrt{\zeta + 4}} + \frac{\gamma_a (x_1 - x_2)^a}{\sqrt{y_1 y_2}} \frac{\beta(\zeta)}{\sqrt{\zeta}} \right)
\end{equation}
where the cross-ratio or the invariant distance $\zeta$ is given by

\begin{equation}
\zeta = \frac{z_{12}^2 + y_{12}^2}{y_1 y_2}
\end{equation}
and $\bar{x} = (-z, \mathbf{x})$ denotes the image point with respect to the boundary. Acting on the ansatz with the Dirac operator gives

\begin{equation}
\begin{aligned}
&\Gamma \cdot D_1 G_{\psi}(x_1, x_2) = \left( y_1 \Gamma^a \partial_{1a} - \frac{d}{2} \Gamma_y \right) G_{\psi}(x_1, x_2) \\
&= \frac{\Gamma_a x_{12}^a \sqrt{\zeta + 4}}{\sqrt{y_1 y_2}} \left( \alpha'(\zeta) + \frac{d}{2} \frac{\alpha(\zeta)}{\zeta + 4} \right) - \frac{\Gamma_y \Gamma_a \bar{x}_{12}^a \sqrt{\zeta}}{\sqrt{y_1 y_2}} \left( \beta'(\zeta) + \frac{d}{2} \frac{\beta(\zeta)}{\zeta} \right).
\end{aligned}
\end{equation}

The massive Dirac equation on this ansatz thus gives a set of coupled equations in $\a(\zeta)$ and $\b(\zeta)$

\begin{equation}\label{ab}
\begin{aligned}
\alpha'(\zeta) + \frac{d}{2} \frac{\alpha(\zeta)}{4 + \zeta} &= -\frac{M_f \beta(\zeta)}{\sqrt{\zeta(4 + \zeta)}} \\
\beta'(\zeta) + \frac{d}{2} \frac{\beta(\zeta)}{\zeta} &= -\frac{M_f \alpha(\zeta)}{\sqrt{\zeta(4 + \zeta)}}.
\end{aligned}
\end{equation}
These equations can be solved by substituting for $\beta(\zeta)$ from the first equation into the second equation giving a second order equation for $\alpha(\zeta)$ 

\beqa
\alpha''(\zeta)+\f{d(\zeta+2)}{\zeta(\zeta+4)}\alpha'(\zeta)+\left(\f{k^2\zeta+4k^2+2k}{\zeta(4+\zeta)^2}-\f{M_f^2}{\zeta(4+\zeta)} \right)\alpha(\zeta)=0
\eeqa
where $k=\f{d}{2}$. This second order equation, which can be mapped to a hypergeometric equation by substituting $\alpha(\zeta)=\zeta^{-|M_f|}(4+\zeta)^{-k}F(x)$, from which we obtain

\beqa
F''(x) + \left[ \frac{1 + 2|M_f|}{x} + \frac{\frac{d}{2} - 1}{1 - x} \right] F'(x) - \frac{|M_f|\left(1 + |M_f| - \frac{d}{2}\right)}{x(1 - x)} F(x)= 0.
\eeqa

This equation has two solutions each giving a choice of the propagator corresponding to two possible boundary fall-offs

\begin{align}
\alpha_+(\zeta) &= -\text{sgn}(M_f)\,C_+\,\zeta^{-|M_f|} (4+\zeta)^{-\frac{d+1}{2}} \, {}_2F_1\!\left(1 + |M_f| - \frac{d+1}{2},\, |M_f|,\, 1 + 2|M_f|,\, -\frac{4}{\zeta}\right) \\
\alpha_-(\zeta) &= +\text{sgn}(M_f)\,C_-\,\zeta^{|M_f|} (4+\zeta)^{-\frac{d}{2}} \, {}_2F_1\!\left(1 - |M_f| - \frac{d+1}{2},\, -|M_f|,\, 1 - 2|M_f|,\, -\frac{4}{\zeta}\right) 
\end{align}
where

\beqa
C_+ = \frac{\Gamma\!\left(\frac{d+1}{2} + |M_f|\right)}{2\pi^{\frac{d}{2}} \, \Gamma\!\left(\frac{1}{2} + |M_f|\right)}~~,~~C_- = \frac{\Gamma\!\left(\frac{d+1}{2} - |M_f|\right)}{2\pi^{\frac{d}{2}} \, \Gamma\!\left(\frac{1}{2} - |M_f|\right)}
\eeqa
The solutions for $\beta(\zeta)$ can be obtained by substituting the above into eq (\ref{ab}) to get

\begin{align}
\beta_+(\zeta) &= -\,C_+\,\zeta^{-|M_f|-\frac{1}{2}} (4+\zeta)^{1-\frac{d+1}{2}} \, {}_2F_1\!\left(1 + |M_f| - \frac{d+1}{2},\, 1 + |M_f|,\, 1 + 2|M_f|,\, -\frac{4}{\zeta}\right)\\
\beta_-(\zeta) &= -\,C_-\,\zeta^{|M_f|-\frac{1}{2}} (4+\zeta)^{1-\frac{d+1}{2}} \, {}_2F_1\!\left(1 - |M_f| - \frac{d+1}{2},\, 1 - |M_f|,\, 1 - 2|M_f|,\, -\frac{4}{\zeta}\right)
\end{align}

Thus the first or the standard solution has in its boundary spectrum a leading boundary fermion of dimension $d/2 + |M_f|$ with the following two-point function

\begin{equation}
\begin{aligned}
G_{\psi}(x_1, x_2) &= \frac{-\Gamma\left(\frac{d+1}{2} + |M_f|\right)}{\Gamma\left(\frac{1}{2} + |m|\right) 2 \pi^{\frac{d}{2}}} \left[ \frac{\Gamma_a x_{12}^a}{\sqrt{y_1 y_2}} \frac{(4 + \zeta)^{1-\frac{d+1}{2}}}{\zeta^{|M_f|+\frac{1}{2}}} {}_2F_1\left(1 + |M_f| - \frac{d+1}{2}, 1 + |M_f|, 1 + 2|M_f|, -\frac{4}{\zeta}\right) \right. \\
&\quad \left. - \operatorname{sgn}(M_f) \frac{\Gamma_y \Gamma_a (\bar{x}_{12})^a}{\sqrt{y_1 y_2}} \frac{1}{\zeta^{|M_f|} (4 + \zeta)^{\frac{d+1}{2}}} {}_2F_1\left(1 + |M_f| - \frac{d+1}{2}, |M_f|, 1 + 2|M_f|, -\frac{4}{\zeta}\right) \right].
\end{aligned}
\end{equation}
This standard quantization is allowed for all values of mass and satisfies the boundary condition $\Gamma_y G_{\psi}(x_1, x_2)|_{y_1 \to 0} = -\operatorname{sgn}(M_f) G_{\psi}(x_1, x_2)|_{y_1 \to 0}$.
The second possible boundary fall-off has a leading boundary spinor with dimension $d/2 - |M_f|$. This, known as the alternative quantization, is only unitary for $|M_f| < 1/2$ and the corresponding two-point function is

\begin{equation}
\begin{aligned}
G_\psi(x_1, x_2) =& \frac{-\Gamma\left(\frac{d+1}{2} - |M_f|\right)}{\Gamma\left(\frac{1}{2} - |M_f|\right) 2\pi^{\frac{d}{2}}} \left[ \frac{\Gamma_a x_{12}^a}{\sqrt{y_1 y_2}} \frac{(4 + \zeta)^{1-\frac{d+1}{2}}}{\zeta^{-|M_f|+\frac{1}{2}}} {}_2F_1\left(1 - |M_f| - \frac{d+1}{2}, 1 - |M_f|, 1 - 2|M_f|, -\frac{4}{\zeta}\right) \right. \\
&\left. + \operatorname{sgn}(M_f) \frac{\Gamma_y \Gamma_a (\bar{x}_{12})^a}{\sqrt{y_1 y_2}} \frac{1}{\zeta^{-|M_f|} (4 + \zeta)^{\frac{d+1}{2}}} {}_2F_1\left(1 - |M_f| - \frac{d+1}{2}, -|M_f|, 1 - 2|M_f|, -\frac{4}{\zeta}\right) \right].
\end{aligned}
\end{equation}
This satisfies the boundary condition $\Gamma_y G_\psi(x_1, x_2)|_{y_1 \to 0} = \operatorname{sgn}(M_f) G_\psi(x_1, x_2)|_{y_1 \to 0}$.

\end{document}